\documentclass[pra, aps, twocolumn, groupedaddress, showpacs, superscriptaddress]{revtex4-2}
\usepackage{amssymb,amsmath,amsthm, color,graphicx,graphicx}
\usepackage{hyperref}
\usepackage{enumerate}
\usepackage{float}
\usepackage{ragged2e}
\usepackage{color}
\usepackage{amsmath}
\usepackage{graphicx}
\usepackage{booktabs}
\usepackage{microtype}
\usepackage{hyperref}
\usepackage{overpic}
\usepackage{orcidlink}
\usepackage[utf8]{inputenc}

\hypersetup{
    colorlinks=true,
    linkcolor=black,    % Color of internal links (e.g., reference numbers)
    citecolor=blue,    % Color of citation links (e.g., \cite{})
    urlcolor=blue       % Color of URL links (e.g., \url{})
}

\newcommand{\ket}[1]{|{#1}\rangle}

\providecommand{\openone}{\leavevmode\hbox{\small1\kern-4.3pt\normalsize1}}

\hypersetup{
    colorlinks=true,
    linkcolor=blue,    % Color of internal links (e.g., reference numbers)
    citecolor=blue,    % Color of citation links (e.g., \cite{})
    urlcolor=blue       % Color of URL links (e.g., \url{})
}

\begin{document}

\title{
Correlated Quantum Environments: From a Single Shared Bath to Frequency-Dependent Channels \\ 
%\textcolor{blue}{Spectral Robustness of Quantum Decoherence-Free Subspaces in Correlated Environments}
}

%\title{Decoherence-Free Subspaces in Correlated Structured Baths: Dynamical Restoration and Protected Logical Operations}

\author{Amine Jaouadi}
\affiliation{
LyRIDS, ECE Engineering School, OMNES Education, 10 rue Sextius Michel, 75015, Paris, France
}

\author{Brieuc Le D\'e}
\affiliation{Department of Chemistry and Biochemistry, University of California, Merced CA 95343, USA}

\author{Alex W. Chin}
%\email{alex.chin@insp.upmc.fr}
\affiliation{Institut des Nanosciences de Paris, Sorbonne Université, CNRS, F-75005 Paris, France}

\author{Michèle Desouter-Lecomte}
\affiliation{
Institut de Chimie Physique, Université Paris-Saclay-CNRS, UMR8000, F-91400 Orsay,
France
}

\date{\today}

%%%%%%%%%%%%%%%%%%%%%%%%%%%%%%%%%%%%%%%%%%%%%%%%%%%%%%%%%%%
\begin{abstract}
Correlations between environmental fluctuations can profoundly affect decoherence and the dynamics of open quantum systems. However, the information required to describe a correlated environment depends on the system subspace explored by the dynamics. In this work, we investigate this dependence using an exchange-coupled two-qubit system longitudinally interacting with two correlated bosonic  baths. We first show that, within the single-excitation subspace, the system couples only to the differential bath coordinate, irrespective of the strength of the bath correlations or the symmetry of the local spectral densities. 
We use this setting to examine the conditions for decoherence-free dynamics. We then extend the analysis to coherences between different excitation subspaces. In this case, the spectral-density matrix can be diagonalized, but its eigenvectors generally depend on frequency. 
We discuss the implications of this feature for the construction of independent bath channels and for the representation of correlated environments. Finally, illustrative numerical examples based on hierarchical equations of motion (HEOM) and thermalized time-evolving density matrix using orthogonal polynomials (T-TEDOPA) are used to investigate the practical consequences of different bath representations. Overall, our results establish a connection between the structure of the system dynamics, the environmental information required for their description, and the choice of an appropriate representation for numerical simulations.

\end{abstract}

\maketitle

%%%%%%%%%%%%%%%%%%%%%%%%%%%%%%%%%%%%%%%%%%%%%%%%%%%%%%%%%%%
\section{Introduction}
%%%%%%%%%%%%%%%%%%%%%%%%%%%%%%%%%%%%%%%%%%%%%%%%%%%%%%%%%%%
The preservation of quantum coherence in open quantum systems is a central challenge in quantum information science \cite{Bennett2000} and quantum technologies \cite{Aolita2015,Streltsov2017,ChinPRL2013,Bredas2017,Mancal2020}. Coupling to the environment is recognized as a major limitation for scalable fault-tolerant architectures \cite{Devitt2013} and this has stimulated renewed interest in understanding correlated decoherence mechanisms and their possible mitigation through passive or active protection strategies \cite{Harper2023}. In many physical situations, %however, the environment cannot be regarded as a collection of independent local reservoirs. Different parts of a quantum system may interact with a common environment or with spatially separated environments whose fluctuations are correlated. Such 
correlations can substantially modify the decoherence processes and may even lead to the emergence of decoherence-free subspaces (DFSs), in which certain quantum coherences are protected against environmental noise \cite{Lidar1998,Lidar1999,Lidar2001,Lidar2014,Quiroz2024,Liu2026}. DFSs continue to attract considerable attention because they naturally complement active quantum error-correcting protocols when correlated and independent errors coexist, making DFS encoding an important ingredient of modern fault-tolerant quantum architectures \cite{Dash2024}. Understanding the conditions under which such protection survives in realistic structured environments therefore remains an important theoretical challenge \cite{Bittner2024}.

In this work, we investigate the dynamics of a generic model : two interacting two-level systems or qubits coupled to correlated bosonic structured environments with symmetric or asymmetric local spectral densities. Most studies of correlated environments assume identical local spectral densities, allowing the spectral correlation matrix to be diagonalized by a frequency-independent transformation \cite{Glebov2009,Ting2015,Loss2024,Burkhard2025} to generate de-correlated collective bath modes. While this symmetric situation constitutes an important reference case \cite{Ishizaki2010,Nalbach2010,Silbey2010,Silbey2012,Schulten2011,Domcke2011}, it represents only one class of physically relevant environments. More generally, heterogeneous systems may interact with different local structured environments while remaining partially correlated. Such situations arise naturally in coupled molecular excitations \cite{DunnettMB2021,Zuehlsdorff2024,LeDe2026}, excitonic complexes \cite{Chin2013,Plenio2017,Makri2023,Burghardt2019,Burghardt2025}, defect centers \cite{Jelezko2006}, superconducting qubits \cite{Viola2020,Zambrini2021,Amezcua2026}, quantum dots \cite{Donnelly2025}, and spin systems \cite{NazirMcCutcheon2016,Yoneda2023}, where interacting two-level quantum systems are embedded in non-equivalent local environments \cite{Lacroix2021}. %In these cases, the local spectral densities need not be identical, and the transformation that diagonalizes the environmental correlation matrix generally becomes frequency dependent.

The two-qubit model provides a particularly useful setting in which to investigate how the system dynamics determine the relevant environmental degrees of freedom. An important feature is the distinction between dynamics restricted to the single-excitation subspace, spanned by $|01\rangle$ and $|10\rangle$, and coherences involving different excitation subspaces. Within the single-excitation subspace, the environmental influence is entirely determined by the differential spectral density. Consequently, a single effective bath is sufficient to describe the dynamics in this subspace. This observation also provides a direct framework for investigating DFS dynamics and the conditions under which environmental correlations protect quantum coherence. In particular, it allows us to distinguish the role of perfect correlations from that of symmetry between the local bath spectra and coupling strengths.

The situation is more general when coherences between different excitation subspaces are considered. The full environmental spectral density matrix must be retained. Independent environmental channels can be identified by diagonalizing the spectral density matrix at each frequency. However, when its eigenvectors depend on frequency, the resulting transformation is not a single frequency-independent rotation of the bath coordinates. %This raises important questions concerning the construction of independent bath channels and their representation in numerical approaches. 
We consider this more general situation. The frequency dependence of the bath eigenmodes is the principal methodological challenge addressed in this work and motivates the use of methods capable of treating correlated environments beyond the conventional frequency-independent description. Generalized formulations of the Hierarchical Equations of Motion (HEOM) \cite{Kubo1989,Ishizaki_2005,Yan2007,Yan2009,Tanimura2006,Tanimura2020,Franco2025,Shi2018,Shi2020,Shi2024,ShiChen2026,NakamuraAnkerhold2026}, explicitly incorporating cross-correlations between environmental fluctuations, provide one possible route \cite{Yan2002,Yan2005,Borrelli2026,Chen2026,LeDe2026}. Alternatively, tensor-network approaches \cite{Pruschke2008,Shi2018,Lovett2023,Lacroix2026} such as Thermalized Time-Evolving Density with Orthogonal Polynomial Algorithm (T-TEDOPA) \cite{Tamascelli2019,Tamascelli2020,Chin2010,Dunnett2021,Lacroix2024,Lacroix2026} allow the treatment of de-correlated environments requiring an explicit construction of frequency-dependent coupling operators \cite{DunnettMB2021,Zuehlsdorff2024,LeDe2026}. We use these two methods here among other efficient advanced software and conceptually distinct frameworks for open system dynamics \cite{Ankerhold2026,Lacroix2026}, for instance the quasi-adiabatic path integral approach (QUAPI) \cite{Makarov1994,Makri1995,Nalbach2010}, the Time Evolving matrix product operator (TEMPO) \cite{Link2024,ZhangShi2025} or or the effective-mode approach of Popp \textit{et} \textit{al.} \cite{Burghardt2019} that reorganizes the correlated vibrational degrees of freedom into a reduced set of collective modes without necessarily de-correlating them.

The purpose of this work is thus twofold. First, we establish how the system subspace and the dynamical processes under consideration determine the amount of environmental information required for an accurate description. Second, we investigate how the resulting spectral structure can be represented in numerical treatments of correlated environments. Through analytical considerations and illustrative numerical examples, we examine the reduction to a single differential bath in the single-excitation subspace, the role of bath asymmetry and residual correlations beyond this subspace, and the implications of frequency-dependent spectral diagonalization for HEOM and T-TEDOPA. %In doing so, we aim to clarify which theoretical and numerical frameworks are best suited for describing these more general open quantum systems. 

\section{Two-Qubit System in Correlated Baths}
\label{sec:two-qubits}
\begin{figure}
\includegraphics[width=.5\textwidth]{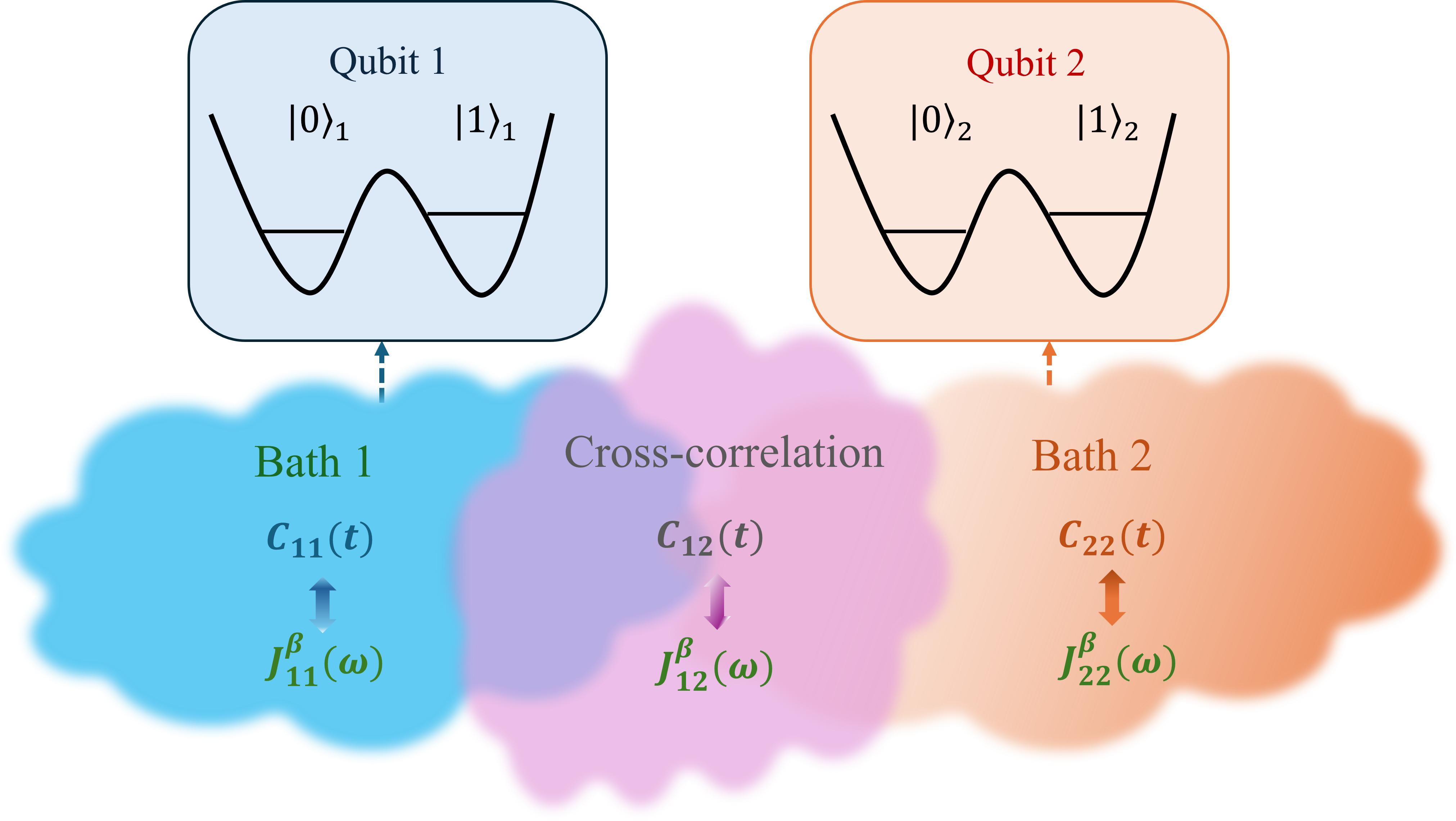}
\caption{
Two qubits coupled to cross-correlated baths described by their local $C_{ii}(t)$ and crossed correlation functions $C_{ij}(t)$ or the corresponding power spectrum densities $J^{\beta}_{ij}(\omega)$ (Eq.(\ref{eq:powerspectrum})).
}
\label{fig:model}
\end{figure}

%%%%%%%%%%%%%%%%%%%%%%%%%%%%%%%%%%%%%%%%%%%%%%%%%%%%%%%%%%%%
We consider a generic two-qubit system. For instance, each qubit is an effective two-level system formed by the lowest localized states of an asymmetrical double-well potential coupled to structured bosonic environments through their position-dependent coupling, which may be approximated by a longitudinal coupling. The two environments may share common vibrational modes, giving rise to correlations between their fluctuations. A schematic representation of the model is shown in Fig.~\ref{fig:model}.  

\subparagraph{Model Hamiltonian.} The total Hamiltonian is partitioned as
\begin{equation}
H = H_S + H_B + H_{SB}
\end{equation}
with the two-qubit system Hamiltonian
\begin{equation}
H_S
=
\frac{\omega_1}{2}\sigma_z^{(1)}
+
\frac{\omega_2}{2}\sigma_z^{(2)}
+
V
\left(
\sigma_+^{(1)}\sigma_-^{(2)}
+
\sigma_-^{(1)}\sigma_+^{(2)}
\right),
\label{eq:Hs}
\end{equation}
where $\sigma_j$ are Pauli matrices, $\omega_{k}$ ($k=1,2$) are the qubit transition frequencies, that will be assumed to be equal $\omega_1 = \omega_2 = \omega_0$ and $V$ is the exchange inter-qubit coupling. $\hbar$ is set to 1 throughout.

The baths are bosonic reservoirs,
\begin{equation}
H_B
=
\sum_{j=1,2}
\sum_k
\omega_{ k}^{(j)}
a_{ k}^{(j)\dagger} a_{k}^{(j)},
\end{equation}
and the system-bath interaction is taken in pure dephasing form : 
\begin{equation}
H_{SB} = \sigma_z^{(1)} \otimes B_1 + \sigma_z^{(2)} \otimes B_2  
\label{eq:Hint}
\end{equation}
or in the product basis set $\left( \left| 00 \right\rangle ,\left| 01 \right\rangle ,\left| 10 \right\rangle ,\left| 11 \right\rangle  \right)$ :
\begin{align}
H_{SB} = Z_1 \otimes B_1 + Z_2 \otimes B_2 \nonumber\\
=\sum\limits_{ij}{|}\left. ij \right\rangle \left\langle \left. ij \right| \right.\otimes ({{z}_{i}}{{B}_{1}}+{{z}_{j}}{{B}_{2}})
\label{eq:Hintbis}
\end{align}
with ${{Z}_{1}}=\sigma _{z}^{(1)}\otimes I,\quad {{Z}_{2}}=I\otimes \sigma _{z}^{(2)}$ where $I$ is the unit matrix in a two-level subspace, $z_0 = +1$ and $z_1 = -1$ and the collective bath operators are :
\begin{equation}
B_j
=
\sum_k
g_{ k}^{(j)}
(a_{ k}^{(j)}+a_{ k}^{(j)\dagger}).
\end{equation}
Each product state couples to a single combination of the baths:  $|01\rangle$ and $|10\rangle$ couple only to $\pm B_D$ and $|00\rangle$ and $|11\rangle$ couple only to $\pm B_S$. The $H_{SB}$ operator may be rewritten in terms of these collective (or sum) $B_S$ and differential $B_D$ bath operators 
\begin{align}
B_D=B_1-B_2 \nonumber \\
B_S=B_1+B_2
\label{eq:BDBS}
\end{align}
as follows :
\begin{equation}
H_{SB}=S_-\otimes B_D+S_+\otimes B_S,
\label{eq:HDS}
\end{equation}
with the symmetric and antisymmetric operators 
\begin{align}
  S_+ &=  (Z_1 + Z_2)/2 \nonumber \\
  S_- &=  (Z_1 - Z_2)/2.
 \label{align:S+S-}
\end{align}

\subparagraph{Correlation of Local Baths.} Even if $H_{SB}$ (Eq.(\ref{eq:Hintbis})) contains no cross terms explicitly, bath correlations are involved in master equations through the correlation matrix 
 \begin{equation}
C_{ij}(t)
=
\langle B_i(t)B_j(0)\rangle,
\label{eq:correlationmatrix}
\end{equation}
where $\left\langle \centerdot  \right\rangle $ is the average over the equilibrated bath described by  $\rho _{B}^{eq}=\exp \left( -\beta {{H}_{B}} \right)/T{{r}_{B}}\left[ \exp \left( -\beta {{H}_{B}} \right) \right]$ with $\beta =1/{{k}_{B}}T$, $T$ being the temperature and ${{k}_{B}}$ the Boltzmann constant.
This correlation matrix occurs directly or via the power spectrum $J_{ij}^{\beta }(\omega )$ :
\begin{equation}
 {{C}_{ij}}(t-\tau )=\frac{\hbar }{\pi }\int_{-\infty }^{\infty }{d\omega J_{ij}^{\beta }(\omega )}{{e}^{i\omega (t-\tau )}}
 \label{eq:powerspectrum}
\end{equation}
with $J_{ij}^{\beta }(\omega )=J_{ij}(\omega )(1+\text{coth}(\beta\omega/2))/2$. $J_{jj}(\omega )$ is the temperature-independent local spectral density
\begin{equation}
J_{jj}(\omega)
= (\pi/\hbar)
\sum_k
g_k^{(j)2}
\delta(\omega-\omega_k)
\end{equation}
with $J_{jj}(-\omega)=-J_{jj}(\omega).$ In the two-bath case, the off-diagonal term can be written in general terms as follows:
\begin{equation}
J_{12}(\omega)=r(\omega)\sqrt{J_{11}(\omega)J_{22}(\omega)}
\label{eq:J12romega}  
\end{equation}
with $-1 \le  r(\omega) \le 1$ which automatically satisfies the positivity constraint of the spectral density matrix and interpolates continuously between fully anti-correlated ($r=-1$), independent ($r=0$) or fully correlated ($r=1$) baths. $r(\omega)$ can be seen as analogous to a correlation coefficient that takes into account the fluctuating signs and amplitudes of the ratio of the coefficients $g_k^{(1)}/g_k^{(2)}$ according to the modes. When the microscopic mode-dependent couplings $g_{k}^{(1)}$ and $g_{k}^{(2)}$ are not specified, the cross spectral density cannot be determined uniquely from $J_{11}$ and $J_{22}$ alone. We therefore adopt in some illustrative applications the phenomenological parametrization
$J_{12}(\omega)=r\sqrt{J_{11}(\omega)J_{22}(\omega)}$ with $|r| \le 1$, which introduces a single parameter quantifying the degree of bath correlation.

\subparagraph{Correlation of the Differential and Sum Baths.}
\paragraph{Single-Excitation Subspace.}
If dynamics remain in one of the subspaces $\{|01\rangle,|10\rangle\}$ or $\{|00\rangle,|11\rangle\}$, the system sees only one of the two baths, $B_D$ or $B_S$ respectively. This holds for any local densities, any correlation $r(\omega)$ and any exchange coupling strength $V$. The corresponding spectral densities are :
\begin{equation}
J_{D}(\omega)=J_{11}(\omega)+J_{22}(\omega)-2J_{12}(\omega).
\label{eq:JD}
\end{equation}
and \begin{equation}
J_{S}(\omega)=J_{11}(\omega)+J_{22}(\omega)+2J_{12}(\omega).
\label{eq:JS}
\end{equation}

The exchange interaction of Eq.~(2) conserves the number of excitations, so that the one-excitation subspace $\{|01\rangle,|10\rangle\}$, is invariant.  The corresponding eigenstates are
\begin{align}
|{{+}}\rangle &=\cos \Theta |10\rangle +\sin \Theta |01\rangle    \nonumber \\
|{{-}}\rangle &=-\sin \Theta |10\rangle +\cos \Theta |01\rangle 
\label{align:psi+-}
\end{align}
with $\tan (2\Theta )=2V/\Delta $ and $\Delta=\omega_1-\omega_2 $. When $\omega_1=\omega_2$, $\Theta=\pi/4$ and the two eigenstates are the symmetric and antisymmetric combinations. The eigenstates may become the logical basis for the encoding of one qubit $(
|0_L\rangle=|-\rangle, |1_L\rangle=|+ \rangle)$. 
The interaction with the baths that is diagonal and thus pure dephasing in the product basis set, becomes off-diagonal in the subspace $(|+\rangle, |-\rangle)$ and induces transitions between these eigenstates. The coupling operator becomes in this subspace:
\begin{equation}
H_{SB}^{(\pm)}=\left( |+\rangle \langle -|+|-\rangle \langle +| \right)\left( {{B}_{1}}-{{B}_{2}} \right).    
\end{equation}
It thus involves only the  differential bath operator $B_D$ associated with the differential spectral density $J_D(\omega)$ (Eq.(\ref{eq:JD})). 
%The dynamics in the one-excitation subspace can then be described in terms of a single effective shared bath associated with the differential coordinate whatever the symmetry of the spectral densities and the correlation coefficient $r(\omega)$. 
This notably simplifies the numerical treatment, for instance with HEOM using a single bath with correlation function $C_{DD}(t)$ or in T-TEDOPA where the spectral density $J_D(\omega)$ can then be mapped onto a single standardT- TEDOPA chain.

\paragraph{Mixing Subspaces.}However, as soon as the dynamics mixes the two subspaces, both $B_D$ and $B_S$ act. This happens for instance with an initial superposed state $(|00\rangle+|01\rangle+|10\rangle+|11\rangle)/2$, and for transverse terms $\sigma_x^{(j)}$ in $H_S$ or $H_{SB}$. The two differential and sum baths are then correlated through the cross spectral density
$J_{DS}(\omega)$ (Eq.(\ref{eq:JDS}))
\begin{equation}
J_{DS}(\omega)= J_{11}(\omega)-J_{22}(\omega).
\label{eq:JDS}
\end{equation}

For identical local baths $J_{DS}(\omega)=0$ so that $B_D$ and $B_S$ are independent collective modes. So, two standardT- TEDOPA chains or HEOM with two independent baths are sufficient. For different local densities $J_{11}(\omega)\neq J_{22}(\omega)$ and $r\neq\pm1$, the correlation $J_{DS}(\omega)$ must be taken into account with numerical methods using explicitly the full correlation matrix in the local or rotated representation but the numerical efficiency may depend on this choice. Alternatively, de-correlating the baths is also a possible way in order to reduce the computational resources.

%%%%%%%%%%%%%%%%%%%%%%%%%%%%%%%%%%%%%%%%%%%%%%%%%%%%%%%%%%%
\subparagraph{De-correlating Baths Transformation.}
\label{sec:bathtransfo}
%%%%%%%%%%%%%%%%%%%%%%%%%%%%%%%%%%%%%%%%%%%%%%%%%%%%%%%%%%%
A key issue for this de-correlating strategy is whether the spectral density matrix $\mathbf{J}^{\beta}(\omega)$ admits a single frequency-independent diagonalization. In principle, the eigenvectors of $\mathbf{J}^{\beta}(\omega)$ depend on frequency :
\begin{equation}
{{\mathbf{J}}^{\beta }}(\omega )=\mathbf{U}(\omega)\mathbf{\Lambda} (\omega ){{\mathbf{U}}^{T }(\omega)}  
\label{eq:diagUomega}
\end{equation}
where $\mathbf{\Lambda} (\omega )$ is the matrix of the eigenvalues $\Lambda_{\pm} (\omega )$  and $\mathbf{U}(\omega)$ may be parametrized by the rotation angle
\begin{equation}
\tan 2\theta(\omega)=\frac{2J_{12}^{\beta}(\omega)}{\delta(\omega)}
\label{eq:tantheta}
\end{equation}
with $\delta (\omega )={{J}_{22}^{\beta}}(\omega )-{{J}_{11}^{\beta}}(\omega )$.
When the local spectral densities are the same ${{J}_{11}^{\beta}}(\omega )={{J}_{22}^{\beta}}(\omega )=J^{\beta}(\omega )$ and $J_{12}^{\beta}(\omega)=r(\omega)J^{\beta}(\omega )$, the angle $\theta$ is equal to $\pi/4$ whatever $r(\omega)$. The transformation matrix is frequency independent and provides the differential and sum collective modes $B_D$ and $B_S$ (Eq.(\ref{eq:BDBS}))
\begin{equation}
 {\mathbf{U}}\mathbf{J}^{\beta}(\omega )\mathbf{U}^{T }
 \label{eq:diagonalisationU}
\end{equation}
with spectral power spectra  
\begin{equation}
{{\Lambda}_{\pm}}(\omega )=(1\pm r(\omega))J^{\beta}(\omega ).   
\label{align:J+J-}
\end{equation}
The transformed system bath operators are the symmetric and antisymmetric operators $S_+$ and $S_-$ (Eq.(\ref{align:S+S-})). 
The other trivial similar case is when the spectral densities are simply proportional over the whole frequency range $J^{\beta}_{11}(\omega)=c J^{\beta}_{22}(\omega)$ and $r$ is constant. Then the corresponding angle is $\tan(2\theta_{c})=2r\sqrt{c}/(1-c)$. In these limiting cases, the bath correlation matrix $\mathbf{C}(t)$ is diagonalized by the same transformation at any time, allowing the environment to be represented by two independent effective baths coupled to frequency independent transformed system operators. This considerably simplifies both the physical interpretation and the numerical treatment by standard open-system techniques. 
Moreover, when the  correlation coefficient $r = \pm 1$, there is only one  non-zero eigenvalue with a single effective shared bath.

% The resulting HEOM parametrization or theT- TEDOPA chain representation is therefore independent of the initial choice of bath coordinates, provided that the full correlation structure is consistently retained but the numerical efficiency may depend on this choice.

In the general case, when $J_{11}^{\beta}(\omega) \neq J_{22}^{\beta}(\omega)$, the angle $\theta(\omega)$ depends on the frequency and at each frequency, the de-correlated effective modes are then:
\begin{equation}
\left( \begin{matrix}
   {{{B}}_{+}}(\omega)  \\
   {{{B}}_{-}}(\omega)  \\
\end{matrix} \right)={{\mathbf{U}}^{T}}(\omega )\left( \begin{matrix}
   {{B}_{i}},{{B}_{j}}  \\
\end{matrix} \right)
\label{eq:newbathca}    
\end{equation}
and the transformed system-bath operators become frequency dependent
\begin{align}
  & {{Z}_{+}}(\omega )=\cos \theta (\omega ){{Z}_{1}}+\sin \theta (\omega ){{Z}_{2}} \nonumber \\ 
 & {{Z}_{-}}(\omega )=-\sin \theta (\omega ){{Z}_{1}}+\cos \theta (\omega ){{Z}_{2}}.
 \label{align:S+S-omega}
\end{align}
The corresponding spectral densities are 
\begin{equation}
{{\Lambda }_{\pm }}(\omega )=\left[ {{J}_{11}^{\beta}}(\omega )+{{J}_{22}^{\beta}}(\omega )\pm \Delta(\omega ) \right]/2
\label{eq:lambda+-}
\end{equation}
with $\Delta=\sqrt{(J_{22}^{\beta}-J^{\beta}_{11})^2+4 (J_{12}^{\beta})^2}$.
 It may be convenient to rewrite the transformed system-bath operators so that the coefficient of $Z_1$ is 1. They then take the form:
\begin{align}
  & {{Z}_{+}^{'}}(\omega )={{Z}_{1}}+{{\eta }_{+}}(\omega ){{Z}_{2}} \nonumber \\ 
 & {{Z}_{-}^{'}}(\omega )={{Z}_{1}}-{{\eta }_{-}}(\omega ){{Z}_{2}} 
 \label{eq:newS+-}
\end{align}
with
\begin{equation}
{{\eta }_{\pm }}(\omega )=\sqrt{\frac{\Delta(\omega )\mp \delta (\omega )}{\Delta(\omega )\pm \delta (\omega )}}.
\label{eq:eta+-}
\end{equation}
The factor removed from the operator is then reintroduced into the spectral density by its square giving new effective spectral densities
\begin{equation}
\Lambda_{\pm}^{'}(\omega)=\frac{\Lambda_{\pm}(\omega)}{1+\eta_\pm^2(\omega)}.
\label{eq:lambdaeff+-}
\end{equation}
In the case of a perfect correlation with $r=\pm1$, the rank of $\mathbf{J}^\beta(\omega)$ is one and one eigenvalue vanishes. Then the unique bath is linked by the system-operator
\begin{equation}
{{Z}_{\pm}^{'}}(\omega )={{Z}_{1}}\pm\sqrt{\frac{{{J}_{22}^{\beta}}(\omega )}{{{J}_{11}^{\beta}}(\omega )}}{{Z}_{2}}
\label{eq:S+}
\end{equation}
with the effective density
\begin{equation}
{{\Lambda }_{+}^{'}}(\omega )={{J}_{11}^{\beta}}(\omega )
\label{eq:lambdaeff+}
\end{equation}
while
\begin{equation}
{{\Lambda }_{-}^{'}}(\omega )=0.    
\end{equation}

%%%%%%%%%%%%%%%%%%%%%%%%%%%%%%%%%%%%%%%%%%%%%%%%%%%%%%%%%%%
\section{Numerical Methods}
\label{sec:opensystem}
%%%%%%%%%%%%%%%%%%%%%%%%%%%%%%%%%%%%%%%%%%%%%%%%%%%%%%%%%%%
The spectral structure of the environment plays a central
role in determining the decoherence dynamics. When dynamics involves only the differential bath $J_D(\omega)$ for any local densities and any correlation $r(\omega)$, standard numerical methods are sufficient. As soon as the dynamics mixes the two subspaces, and the qubits experience different environments $J_{11}(\omega)\neq J_{22}(\omega)$, a more sophisticated treatment is required. We use here HEOM or T-TEDOPA.  Both methods involve different representations of the baths and numerical resources. The pure-dephasing model benchmark \cite{Breuer2002} provides a stringent validation of numerical implementations before moving to more general models where the system and bath couplings no longer commute and no exact analytical solution is available.

%%%%%%%%%%%%%%%%%%%%%%%%%%%%%%%%%%%%%%%%%%%%%%%%%%%%%%%%%%%
\subparagraph{HEOM.}
%%%%%%%%%%%%%%%%%%%%%%%%%%%%%%%%%%%%%%%%%%%%%%%%%%%%%%%%%%
The hierarchical equations of motion 
\cite{Kubo1989,Ishizaki_2005,Tanimura2006,Tanimura2020},
 provide numerically exact reduced dynamics for Gaussian bosonic baths. Unlike perturbative or time-convolutionless approaches, HEOM is non-perturbative in system-bath coupling and accurately captures strong non-Markovian memory effects. The HEOM formalism replaces the time non-local equation 
 \begin{equation}
\frac{d\rho(t)}{dt}
=
{\mathcal{T}_{+}}\int_0^t d\tau
{K}^{(2)}(t,\tau)\rho(t)
\end{equation}
where 
\begin{equation}
{{K}^{(2)}}(t,t')\centerdot =-\frac{1}{{{\hbar }^{2}}}T{{r}_{B}}\left[ {{H}_{SB}}(t),\left[ {{H}_{SB}}(t'),\centerdot \rho _{B}^{eq} \right]\text{ } \right]
\label{eq:cumulantorder2}
\end{equation}
is the second order cumulant and $\mathcal{T}_{+}$ is the time ordering operator, by a time local system of coupled equations among auxiliary operators (ADOs) that are matrices having the dimension of the system density matrix. The limitation at the second order is exact for Gaussian baths \cite{Ishizaki_Fleming2009,Fleming2010}. The key of the HEOM approach is the expansion of each element $C_{lm}(t)$ of the two-time bath correlation matrix (Eq.(\ref{eq:correlationmatrix})) as a sum of exponential functions \cite{Tokieda2025}
\begin{equation}
C_{lm}(t) = \sum_k^{K_{lm}}
\alpha_{k}^{(lm)}
e^{-v_{k}^{(lm)} t},
\label{eq:expansionCij}
\end{equation}
where the coefficients $\alpha_{k}^{(lm)}$ and exponents $v_{k}^{(lm)}$ depend on the bath spectral density. 
%\paragraph{Dynamics mixing the subspaces}
The system reduced density matrix is embedded in a hierarchy of ADOs $\rho_{\mathbf n}(t)$ labeled by the multi-index $\mathbf n=(n_1,n_2,\dots)$ giving the occupation number in each artificial decay mode of expansion (\ref{eq:expansionCij}) for each element $C_{lm}(t)$. The reduced density matrix corresponds to the root ADO $\rho_S=\rho_{\mathbf0}$. The crossed terms increase the number of ADOs. The coupled equations are then: 
\begin{align}
  & {{{\dot{\rho }}}_{\mathbf{n}}}={\mathcal{L}_{S}}{{\rho }_{\mathbf{n}}}+i\sum\limits_{l,m=1}^{{{N}_{B}}}{\sum\limits_{k=1}^{{{K}_{lm}}}{{{n}_{k}^{(lm)}}{{\nu }_{k}^{(lm)}}{{\rho }_{\mathbf{n}}}}} \nonumber \\
 & -i\sum\limits_{l=1}^{{{N}_{B}}}{\left[ {Z_{l}},\sum\limits_{m=1}^{{{N}_{B}}}\sum\limits_{k=1}^{{K}_{lm}}{{{\rho }_{\mathbf{n}_{k}^{(lm)+}}}} \right]}  \nonumber \\ 
 & -i\sum\limits_{l,m=1}^{{{N}_{B}}}{\sum\limits_{k=1}^{{{K}_{lm}}}{{{n}_{k}^{(lm)}}\left( {{\alpha}_{k}^{(lm)}}{Z_{l}}{{\rho }_{\mathbf{n}_{k}^{(lm)-}}}-{{\alpha}^{(lm)*}_{k}}{{\rho }_{\mathbf{n}_{k}^{(lm)-}}}{Z_{m}} \right)}}  
\label{align:HEOMcorre}
\end{align}
with $N_B=2$. The rising $\mathbf{n}_{k}^{+}=\left\{ {{n}_{1}},\cdots ,{{n}_{k}}+1,\ldots ,{{n}_{K}} \right\}$ and  descending $\mathbf{n}_{k}^{-}=\left\{ {{n}_{1}},\cdots ,{{n}_{k}}-1,\ldots ,{{n}_{K}} \right\}$ matrices are those for which the occupation number differs by one unit in the hierarchy ${{n}_{k}}\to {{n}_{k}}\pm 1$. The crossed terms are removed when $\mathbf{J}^{\beta}(\omega)$ may be diagonalized by a single frequency independent matrix (see Sec.\ref{sec:bathtransfo}) or by the best approximate matrix (Eq.(\ref{eq:diagonalisationU})) \cite{LeDe2026}. 

%The simulations with de-correlated multi baths may be done by using different software such as QuTip (QuTip-BOFiN HEOMSOLVER) \cite{QuTiP-BoFiN2023} or HEOM-MB (HEOM for multi baths) \cite{Tanimura2024} or mpsqd (A matrix product state based Python package to simulate closed and open system quantum dynamics) \cite{Guan-Shi2024}. The correlated simulations are done in our applications with a in-house developed HEOM software \cite{Jaouadi2022,Mangaud2023,LeDe2024} extended to treat the correlated case \cite{LeDe2026}.

The number of ADOs increases rapidly with the number of decay modes of all the correlation functions. It is given by ${{N}_{\text{ADO}}}=\frac{\left( L+K \right)!}{L!K!}$ with $K=\sum\nolimits_{l,m=1}^{2}{{{K}^{(lm)}}}$. The computational cost depends strongly on the choice of the spectral-density parametrization and the strategy to determine the poles of $J_{lm}^\beta(\omega)$. One may either decompose the spectral density and the Bose function separately, or directly fit the thermally weighted spectral function $J(\omega)n_\beta(\omega)$ using a set of free poles \cite{Xu2022,LeDe2024}. In the separated strategy, different approaches can be adopted to construct this decomposition of the Bose function, based on Matsubara \cite{Lambert2019} or Padé poles \cite{Yan2022}. These different representations can lead to substantially different numbers of exponential contributions and hence different numbers of auxiliary density operators (ADOs) for a given accuracy. The numerical cost can increase rapidly as the temperature decreases, since a large number of Matsubara terms is required \cite{Lambert2019,LeDe2024}.  

%%%%%%%%%%%%%%%%%%%%%%%%%%%%%%%%%%%%%%%%%%%%%%%%%%%%%%%%%%
\subparagraph{T-TEDOPA.}
\label{sec:TEDOPA}
%%%%%%%%%%%%%%%%%%%%%%%%%%%%%%%%%%%%%%%%%%%%%%%%%%%%%%%%%%
T-TEDOPA maps the continuous environment into a chain of oscillators and treats the dynamics of both the open quantum system and the environmental chain modes in Hilbert space at a finite temperature \cite{Tamascelli2019,Tamascelli2020,Chin2010,Dunnett2021,Lacroix2024,Lacroix2026}. The system and chain wave-functions are represented as a Matrix Product State (MPS) \cite{Prior2010}. The chain mapping for a given bath is done by sampling the temperature dependent spectral density $J^{\beta}(\omega)$ on the extended frequency domain comprising negative frequencies. The unitary transformation is built with orthogonal polynomials determined by a three-term recurrence relation \cite{Chin2010,deVega2015}. The  excitation in each chain mode is fixed by the Fock space of dimension $d$. This configuration leads to the MPS representation formed by a chain of tensor $d$-dimensional cores bounded by the bond dimension $b$.

When the system is coupled to correlated baths, the T-TEDOPA method may take into account the frequency dependence of the transformation $\mathbf{U(\omega)}$ (Eq.(\ref{eq:diagUomega})). At each frequency, the diagonalization of $\mathbf{J}^{\beta}(\omega)$ provides two independent baths with spectral densities $\Lambda_\pm(\omega)$ and system operators themselves dependent on $\omega$ (Eqs.(\ref{align:S+S-omega}) or (\ref{eq:newS+-})). After this transformation, the $H_{SB}$ operator can then be expressed in terms of independent spectral channels, with coupling amplitudes determined by \(\sqrt{\Lambda_\pm(\omega)}\):
\begin{equation}
 {{H}_{SB}}=\sum\limits_{\mu =+,- }{\int{d}}\omega {{Z}_{\mu }}(\omega )\sqrt{\Lambda _{\mu }^{{}}(\omega )} {{b}_{\mu ,\omega }} .
 \label{eq:HSBTEDOPA}
\end{equation}

The chain mapping for each channel $\pm$ is made with the orthonormal polynomials \(p_{\pm,n}(\omega)\) associated with the normalized measure $d\mu_\pm(\omega)=
\frac{\Lambda_\pm(\omega)}{\eta_\pm}\,d\omega$ where 
$\kappa_\pm=\int d\omega\,\Lambda_\pm(\omega)$.
The system-to-chain coupling coefficients are
\begin{equation}
g_{i,n}^{(\pm)}
=\frac{1}{\sqrt{\kappa_\pm}}
\int d\omega\,
\Lambda_\pm(\omega)
U_{i\pm}(\omega)
p_{\pm,n}(\omega). 
\label{eq:gn_TEDOPA}
\end{equation}
These coefficients quantify how strongly each site $Z_i$ of the system operator couples to each site $n$ of a given chain $\pm$. Frequency-dependent eigenvectors generally produce non-zero couplings to higher chain sites, inducing long range system-to-chain coupling. The long range interaction  may be schematized as follows:
\begin{equation}
\begin{matrix}
   {{Z}_{1}} & {} & {} & {} & {} & {}  \\
   \downarrow  & {} & {} & {} & {} & {}  \\
   \text{ }{{b}_{\pm ,0}} & \leftrightarrow  & \text{ }{{b}_{\pm ,1}} & \leftrightarrow  & \text{ }{{b}_{\pm ,2}} & \leftrightarrow \cdots   \\
   \uparrow  & {} & \uparrow  & {} & \uparrow  & {}  \\
   \pm {{Z}_{2}} & {} & \pm {{Z}_{2}} & {} & \pm {{Z}_{2}} & {} \nonumber \\
\end{matrix}
\end{equation}

In contrast, if the eigenvectors are frequency-independent, orthogonality gives
$g_{i,n}^{(\pm)} =\sqrt{\kappa_\pm}U_{i\pm}\delta_{n0}$ so that each channel couples to the system only through its first chain site without any long range interaction. 

This first parametrization of $H_{SB}$ is based on the factorization 
\begin{equation}
\mathbf{J}^{\beta}\omega)=A_D(\omega)A_D^T(\omega)
\label{eq:AD}
\end{equation}
by a $A_D$ matrix built from the spectral representation $A_D(\omega)=\mathbf{U}(\omega)\sqrt{\mathbf{\Lambda}(\omega)}$ (or $A_D^{'}(\omega)=\mathbf{U}^{'}(\omega)\sqrt{\mathbf{\Lambda}^{'}(\omega)}$) with the convention of unnormalized eigenvectors and corresponding effective densities $\Lambda_{\pm}^{'}(\omega)$ (Eq.(\ref{eq:lambdaeff+-})) \cite{LeDe2026} (the subscript $D$ is chosen for Diagonalization following the notation of ref.\cite{LeDe2026}). The coupling operators are then given by $\widetilde{\textbf{Z}}=A_D^\dagger\textbf{Z}$ while the bath coordinates are transformed by $\textbf{b}=A_D^{-1}\textbf{B}$ with $\textbf{B}=(B_1,B_2)$. Another similar possibility consists in using the spectral representation  $\mathbf J_{ds}^\beta(\omega)$ in the differential/symmetric basis 
\begin{equation}
\mathbf J_{ds}^\beta(\omega)= \begin{pmatrix} J_{D}^\beta(\omega)&J_{DS}^\beta(\omega)\\ J_{DS}^\beta(\omega)&J_{S}^\beta(\omega) \end{pmatrix} 
\label{eq:JDDJSSJDS}
\end{equation}
with 
\begin{equation}
\mathbf J_{ds}^\beta(\omega)=A_{ds}(\omega)A_{ds}^T(\omega).
\label{eq:Ads}
\end{equation}
The eigenvalues are the same but the combination of the coupling operators now involves both the $S_+$ and the $S_-$ operators (Eq.(\ref{align:S+S-})).
The spectral representation is particularly useful for understanding the structure of environmental correlations: it reveals the dominant fluctuation directions, and provides a natural characterization of the frequency dependence of the effective system–bath coupling operators. It therefore offers a physically transparent description of the independent spectral channels, although it does not necessarily lead to the most efficient numerical chain representation.

From a numerical perspective, a Cholesky factorization of $\mathbf{J}_{ds}^\beta(\omega)$ may offer practical advantages. In particular, it allows one to construct independent bath coordinates while explicitly prioritizing the differential channel $J_D(\omega)$, which is the relevant one within the one-excitation subspace. Writing
\begin{equation}
\mathbf{J}_{ds}^\beta (\omega)=A_C(\omega)A_C^T(\omega),
\label{eq:AC}
\end{equation}
the lower-triangular Cholesky factor is
\begin{equation}
A_C(\omega)= \begin{pmatrix} \sqrt{J_{D}^\beta(\omega)}&0\\[2mm] \dfrac{J_{DS}^\beta(\omega)}{\sqrt{J_{D}^\beta(\omega)}}& \sqrt{J_{S}^\beta(\omega)-\dfrac{(J_{DS}^{\beta}(\omega))^2}{J_{D}^\beta(\omega)}} \end{pmatrix}.   
\end{equation}
The Cholesky factorization of $J_{ds}(\omega)$ defines new independent bath coordinates through $\widetilde{\mathbf{b}}(\omega)=A_C^{-1}(\omega)\mathbf B_\pm(\omega)$ with $\mathbf B_\pm=(B_S,B_D)$ (Eq.(\ref{eq:BDBS})). Consequently, the corresponding system coupling operators are transformed according to $\widetilde{\mathbf S}(\omega)=A_C^T(\omega)\mathbf S$ with $\mathbf{S}=(S_+,S_-)$ (Eq.(\ref{align:S+S-})). The system–bath interaction can then be written as
\begin{align} 
H_{SB}=\int_0^\infty d\omega\, \Bigg\{& \sqrt{J_{D}(\omega)}\left[S_- +\frac{J_{DS}(\omega)}{J_{D}(\omega)}\,S_+ \right] \tilde{b}_1(\omega) \nonumber\\[2mm] +& \sqrt{ J_{S}(\omega) -\frac{J_{DS}^2(\omega)}{J_{D}(\omega)} } S_+ \tilde{b}_2(\omega) \Bigg\}
\end{align}
where $\widetilde{b}_1(\omega)$ and $\widetilde{b}_2(\omega)$ are independent elementary bath coordinates. This representation has  useful properties. First, the first bath channel is explicitly associated with the differential operator $S_-$, with the asymmetry-induced mixing described by the ratio $J_{DS}^\beta/J_{D}^\beta$. Second, the second chain couples only to $S_+$, through its first site. The Cholesky representation offers a flexible alternative that may be numerically advantageous for chain mapping, especially when the differential channel is the main focus. The choice between the spectral factorization $A_{D}$ or $A_{ds}$ and the Cholesky factorization $A_C$ can be guided by the frequency dependence of the spectral densities and of the correlation coefficient $r(\omega)$. The Cholesky representation may be more convenient when the differential and symmetric spectral components, especially the ratio $J_{DS}^\beta(\omega)/J_{D}^\beta(\omega)$, vary weakly with frequency. In the latter case, the system coupling operators remain approximately frequency independent, potentially leading to more localized system-to-chain couplings inT- TEDOPA. On the contrary, the factorization by $A_D$ may be particularly appealing when $r = 1$ and the operator $Z_1$ attached to the single chain have a smooth coupling ratio $J_{22}^\beta(\omega)/J_{11}^\beta(\omega)$. For $r(\omega)=1$, the spectral-density matrix is rank-one, and all three factorizations $A_{\mathrm{D}}$, $A_{\mathrm{C}}$, and $A_{ds}$ reduce to a single effective bath channel. They differ in the way this single bath is constructed and in the combination of system operators associated with it. The different factorizations are illustrated in Appendix \ref{sec:app_TEDOPA}. 

Another factorization matrix denoted $A$ in ref.\cite{LeDe2024} corresponds to an orthogonal rotation of $A_D$. It has been proposed in T-TEDOPA applications for excited states dynamics to define two chains that are quasi de-correlated  \cite{DunnettMB2021,Zuehlsdorff2024,Hunter2024}.

As a possible extension, a block-Lanczos mapping could be investigated to preserve the multichannel structure of correlated environments directly in a block-tridiagonal chain representation \cite{Iglesia2023}. This may provide an alternative to frequency-dependent bath factorization by retaining the initial correlation is a strategy similar to the correlated HEOM (Eqs.(\ref{align:HEOMcorre})), although its numerical advantages remain to be assessed.

In T-TEDOPA, the computational cost is primarily determined by the number of chains and of sites, together with the Fock-space truncation $d$ and of the bond length $b$. For each chain, the numerical resource is $Ndb^2$. The number of sites $N$ depends on the spectral-density representation, and the frequency interval retained in the chain mapping. In particular, the temperature modifies the effective spectral density. At lower temperatures, the negative-frequency contribution becomes progressively less significant, potentially allowing a narrower frequency interval and a shorter chain. Unlike what happens with the HEOM method, the cost can decrease as the temperature decreases \cite{Dunnett2021,LeDe2024}.

%%%%%%%%%%%%%%%%%%%%%%%%%%%%%%%%%%%%%%%%%%%%%%%%%%%%%%%%%%%
\section{Illustrative Applications}
%%%%%%%%%%%%%%%%%%%%%%%%%%%%%%%%%%%%%%%%%%%%%%%%%%%%%%%%%%%
In the simulations, the qubit frequency $\omega_0$ is taken as unit of energy. $\hbar=1$ and $k_B=1$ so that the temperature is given in units of the qubit frequency $\omega_0$ and times in units of $1/\omega_0$. We first analyze the pure dephasing case with identical or different correlated structured baths. We then consider the exchange interaction and a uniform transverse-field Hamiltonian that couples the different subspaces. 

%%%%%%%%%%%%%%%%%%%%%%%%%%%%%%%%%%%%%%%%%%%%%%%%%%%%%%%%%%%
\subsection{Dynamics within the Single-Excitation Subspace}
%%%%%%%%%%%%%%%%%%%%%%%%%%%%%%%%%%%%%%%%%%%%%%%%%%%%%%%%%%%
When the environment can be represented as shared effective baths, the correlation effect is intimately connected to the existence of a DFS. When the baths are fully correlated or anti-correlated, i.e. $r(\omega)=\pm1$ and $J_{11}^\beta(\omega)=J_{22}^\beta(\omega)$, the corresponding spectral density $J_D^\beta(\omega)=0$ (Eq.(\ref{eq:JD})) or $J_S^\beta(\omega)=0$ (Eq.(\ref{eq:JS})). The DFS subspace is then $\mathcal E_{DFS_+}= \{\ket{01}, \ket{10}\}$ (with $J_D^\beta(\omega)=0$) or $\mathcal E_{DFS_-} = \{\ket{00},\ket{11}\}$ (with $J_S^\beta(\omega)=0$). The exchange interaction does not affect this condition, since it acts entirely within the single-excitation subspace. We will analyze the robustness of the $\mathcal E_{DFS_+}$ case.  

\begin{figure}
\includegraphics[width=\columnwidth]{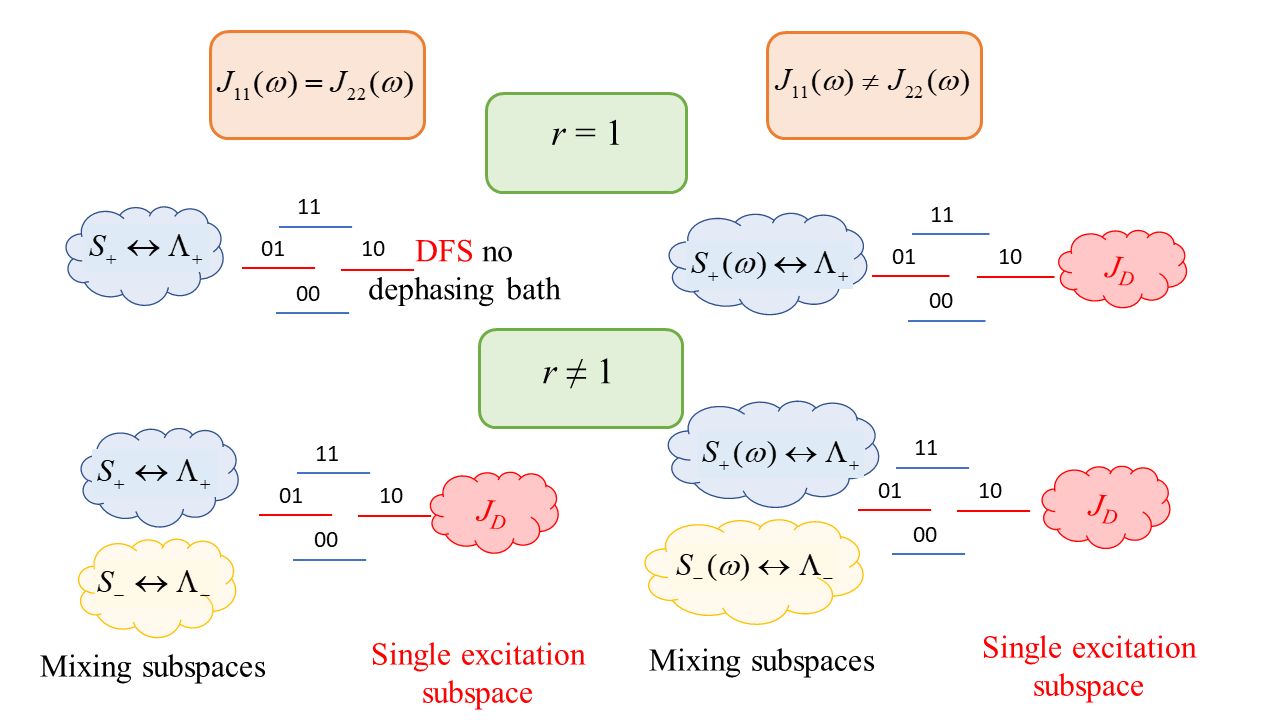}
\caption{Schematic representation of the coupling with correlated baths in four situations. When dynamics are restricted to the single-excitation subspace, the coupling is due to the differential spectral density $J_D^\beta(\omega)=J_{11}^\beta(\omega)+J_{22}^\beta(\omega)-2J_{12}^\beta(\omega)$ only. Dynamics mixing the subspaces may be treated by one (for $r=1$) or two de-correlated baths (for $r\neq1$) with frequency-dependent coupling operators when $J_{11}^\beta\neq J_{22}^\beta$. }
\label{fig:DFS}
\end{figure}

When $J_{11}^\beta(\omega) = J_{22}^\beta(\omega)$ and the correlation is not perfect $r(\omega)\neq 1$ or when $r(\omega)=1$ but $J_{11}^\beta(\omega)\neq J_{22}^\beta(\omega)$, the differential spectral density $J_D^\beta(\omega)$ does not vanish anymore. The DFS loses its robustness more or less quickly depending on the shape of this spectral density. The robustness of the  DFS is measured through the modulus of the coherence $|\rho_{01,10}(t)|$ when the initial state is the Bell state $\ket{+} = (\ket{01}+\ket{10})/{\sqrt2}$. Figure \ref{fig:DFS} schematizes the different situations.

%%%%%%%%%%%%%%%%%%%%%%%%%%%%%%%%%%%%%%%%%%%%%%%%%%%%%%%%%%%
%\subsubsection{Identical local baths}
\subparagraph{Identical local baths.}
%%%%%%%%%%%%%%%%%%%%%%%%%%%%%%%%%%%%%%%%%%%%%%%%%%%%%%%%%%%
We first consider a pure dephasing case without exchange ($V=0)$. Dynamics can then be treated by the cumulant at second order (Appendix \ref{subsec:cumulant}) and is a numerical benchmark for a HEOM  \cite{Kubo1989,Ishizaki_2005,Yan2007,Yan2009,Tanimura2006,Tanimura2020,Shi2024,Yan2002,Yan2005,SongShi2017,Tanimura2024} or T-TEDOPA dynamics \cite{Tamascelli2019,Tamascelli2020,Chin2010,Dunnett2021,Lacroix2024,Lacroix2026} that are necessary as soon as $H_{SB}$  do not commute with $H_S$ anymore or when dynamics mix different subspaces.

When $J_{11}^\beta(\omega) = J_{22}^\beta(\omega)$, bath correlation suppresses the differential decoherence channel when $r=1$ and can cooperate with structured memory effects to extend the DFS lifetime when $r\neq1$. We compare three local bath spectral densities:  broadband Drude-Lorentz (DL) (Eq.(\ref{eq:Drude})), underdamped Brownian oscillator (BO) (Eq.(\ref{eq:BO})), and shifted Drude-Lorentz (SDL) (Eq.(\ref{eq:ShiftedDrude})) spectral densities illustrating qualitatively different mechanisms of protection. They are shown in Fig. \ref{fig:spectraldensities} and their characteristics are summarized in Appendix \ref{sec:app_spectraldensities}. These baths allow us to disentangle three distinct mechanisms influencing DFS stability: the correlation effects controlled by $r$, the spectral resonance effects controlled by the width $\gamma$ and the central frequency $\Omega_0$, and non-Markovian memory effects due to the bath structure.

\begin{figure}
\includegraphics[width=\columnwidth]
{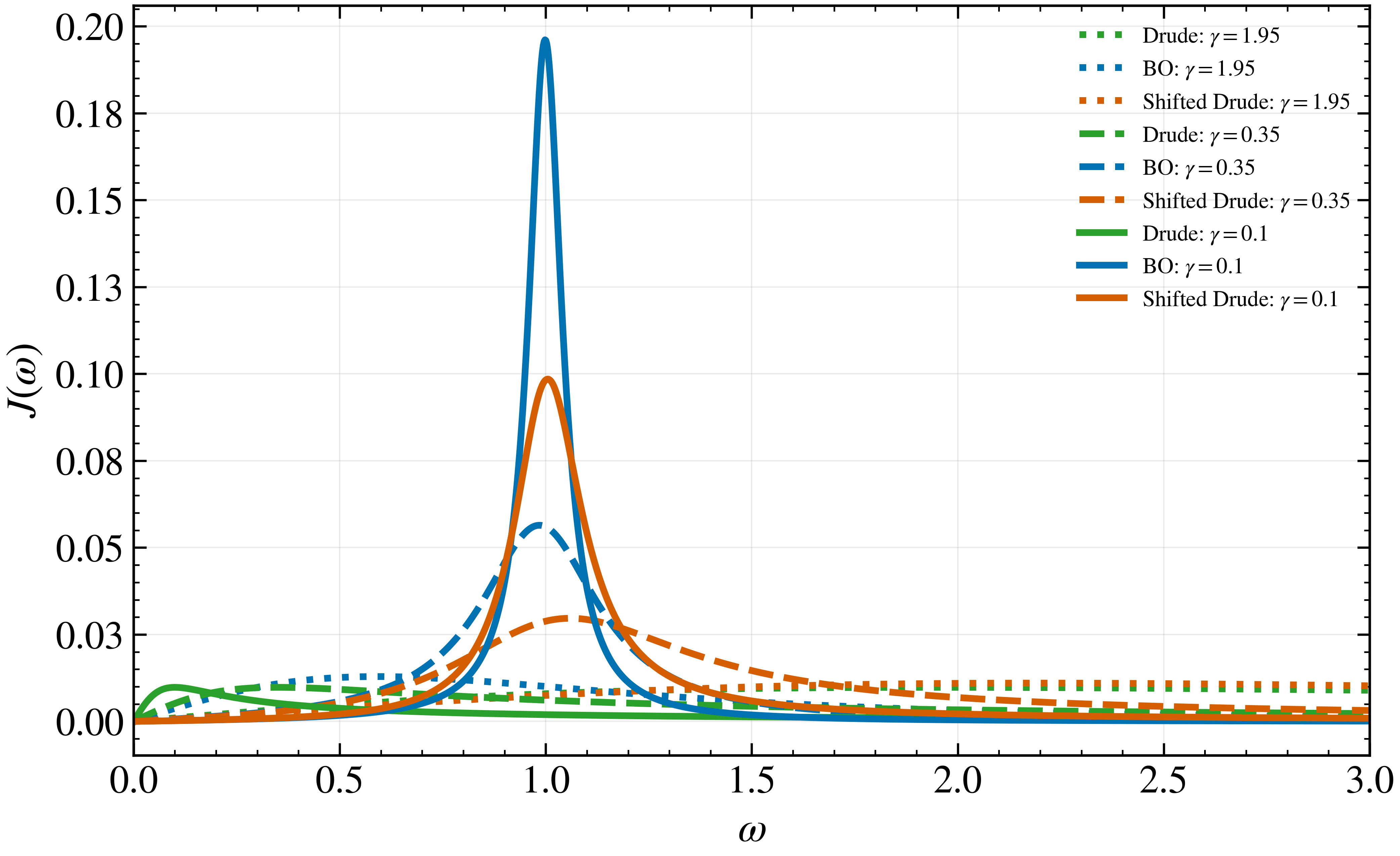}
\caption{ Representative spectral densities used in this work: Drude-Lorentz (Eq.(\ref{eq:Drude})), shifted Drude (Eq.(\ref{eq:ShiftedDrude})), and underdamped Brownian oscillator (Eq.(\ref{eq:BO})). The spectral densities have the same reorganization energy (Eq.(\ref{eq:renormalisation})) $\lambda = 0.01$ and the same central frequency $\Omega_0=1$ for different widths $\gamma$. These interpolate between broadband Markovian reservoirs, resonant structured baths, and strongly non-Markovian environments. }
\label{fig:spectraldensities}
\end{figure}

\begin{figure*}
\includegraphics[width=0.8\textwidth]{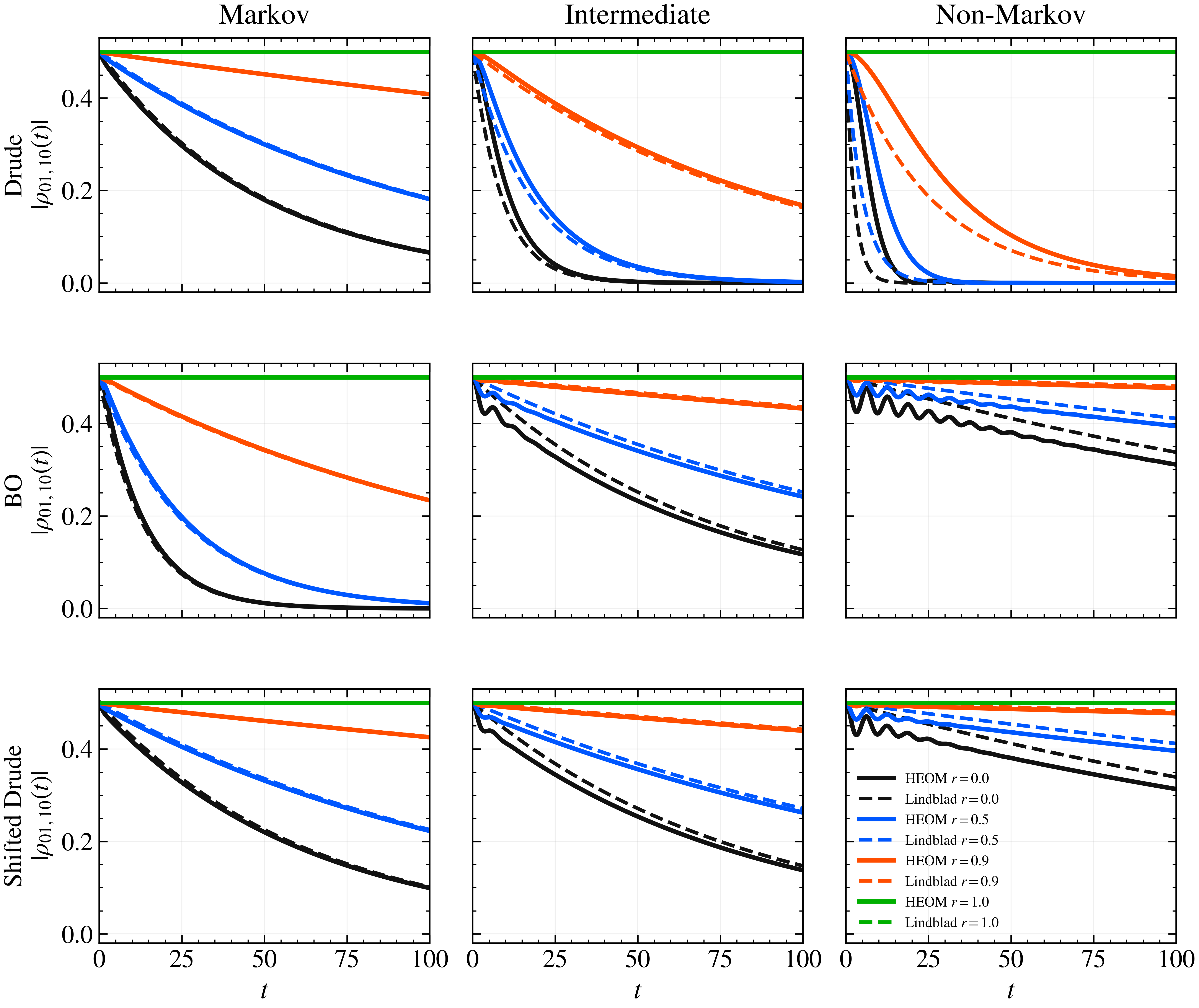}
\caption{Modulus of the coherence as function of time. First row : Drude-Lorentz density Eq.(\ref{eq:Drude}). Second row: BO density Eq.(\ref{eq:BO}). Third row: SDL density Eq.(\ref{eq:ShiftedDrude}). Markov regime: $\gamma = 1.95$:  intermediate regime: $\gamma = 0.35$ and non-Markov regime:  $\gamma = 0.1$. 
The renormalization energy is the same, $\lambda = 0.01$ and the central frequency $\Omega_0$ is
in resonance with the frequency qubit $\omega_0$. 
The temperature is the same for all cases $T = 0.25$. }
\label{fig:dfscohDrude}
\end{figure*}

Figure \ref{fig:dfscohDrude} analyzes the robustness of the DFS with the correlation parameter $r$ for three spectral densities having the same renormalization energy  
\begin{equation}
\lambda =\frac{1}{\pi }\int_{0}^{\infty }{\frac{J(\omega )}{\omega }}d\omega, 
\label{eq:renormalisation}
\end{equation}
(here $\lambda = 0.01$) and the same central frequency $\Omega_0=1$ in resonance with the qubit frequency for BO and SDL. The temperature is $T=0.25$. Only the width $\gamma$ is varying and therefore the memory time $\tau_M \approx \gamma^{-1}$. %The dephasing is always the fastest in the uncorrelated case with $r=0$. 

(a) \textit{Markovian} \textit{regime}. A Markovian behavior is expected when the memory is smaller than the typical timescale of the system $\tau_M << \tau_S$ where $\tau_S$ may be related to the system energy gap $1/\omega_0$. However, for the pure dephasing case, a better criterion is provided by the Lindblad rate $\Gamma$ (see Appendix \ref{sec:app_Lindblad}) that must be shorter than the spectral width to remain in the Markovian regime $\Gamma << \gamma$. According to this criterion, the left panels illustrate a Markovian case since the broad densities with $\gamma=1.95$ provide a short memory $\tau_M=0.5$. The Lindblad equation (see Appendix \ref{sec:app_Lindblad}) is valid in this regime and agrees with the cumulant or HEOM simulation. The DFS space is not robust already for $r = 0.9$. The strong dephasing is mainly due to the low frequencies which play an important role in these broad densities. 

(b) \textit{Intermediate} \textit{regime}. The central panels correspond to an intermediate regime where the bath memory is slightly longer than the system dynamics $\tau_M = 2.9 $. The BO and the SDL densities are more peaked around the central frequency $\Omega_0$, while the Drude case remains flat and leads to stronger dephasing due to the low frequencies. Signs of information backflow are observed mainly for the BO spectral density. 

(c) \textit{Non-Markovian} \textit{regime}. Now $\gamma = 0.1$ so that the bath memory is very long $\tau_M = 10$. The trends observed in the previous example are becoming more pronounced. The BO and SDL densities present a sharp peak at $\Omega_0=1$, while the Drude density remains peaked at low frequency, which explains the ultra fast decoherence. In the Drude case, the non-Markovian dynamics predict a slower decay than the Lindblad estimation. The strongly structured BO and SDL densities preserve the coherence, while when $r \neq 1$, the broadband Drude-Lorentz density is insufficient for strong coherence protection.

In summary, in each example, correlations always slow down the decoherence with respect to the uncorrelated case $r=0$. Identical correlated underdamped structured baths generate long-lived environmental memory. The differential decoherence channel becomes strongly reduced, and the impact on DFS robustness is substantial. This is therefore a passive stabilization mechanism: memory acts not by reconstructing lost coherence but by strongly reducing the rate at which coherence is lost.
When the density presents very sharp peaks, the non-Markovian backflows appear as decaying oscillatory revivals. These oscillatory restorations are direct signatures of environmental information backflow. %Their amplitude is higher in the uncorrelated cases $r=0$, and this revival pattern slowly decreases when $r$ increases. The structured correlated reservoirs can partially restore protected quantum states. The environment acts as a coherence-return channel rather than merely a de-cohering reservoir.

\begin{figure*}
\centering

%\subfloat{
\includegraphics[width=0.4\textwidth]{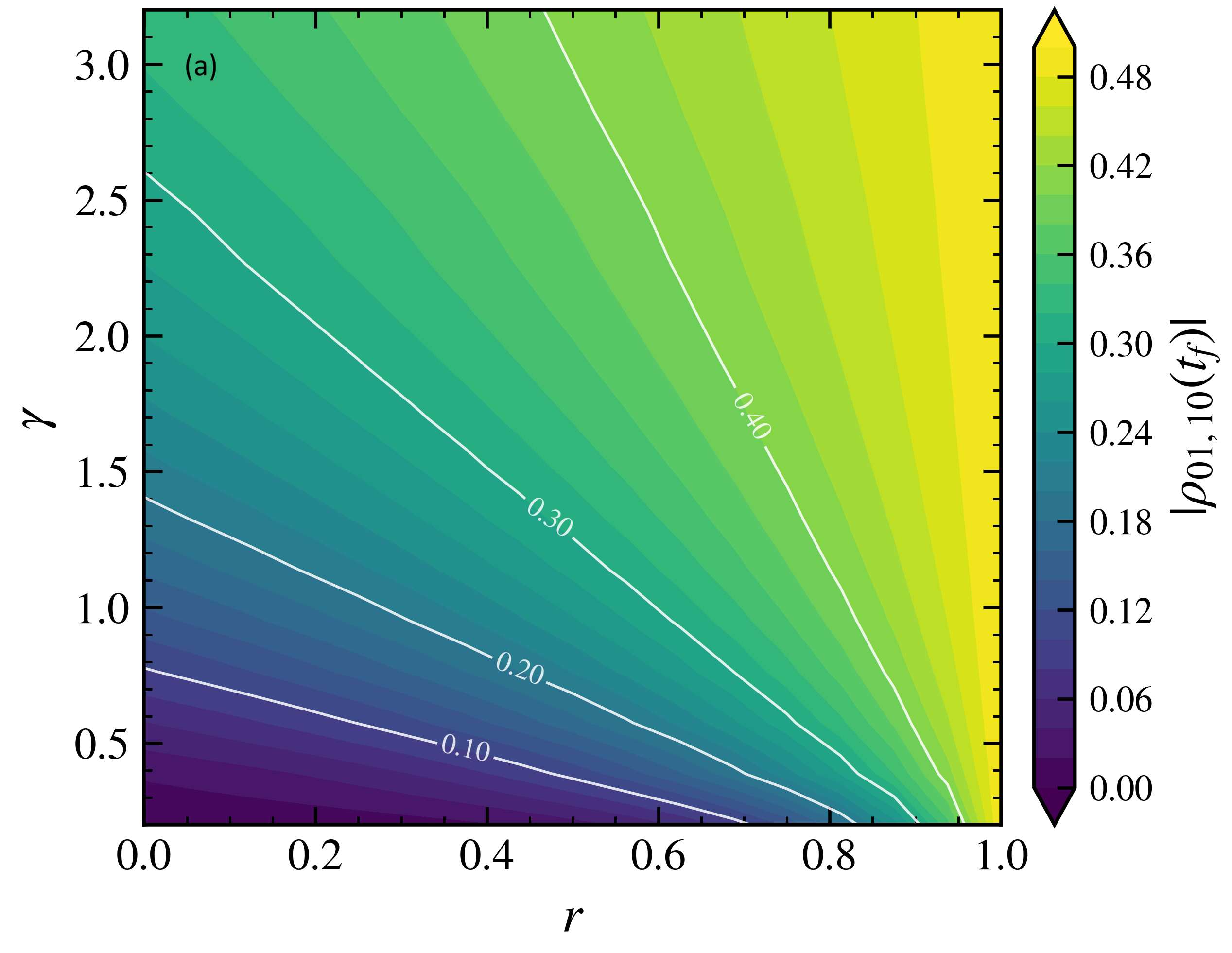}
%}
%\hfill
%\subfloat{
\includegraphics[width=0.4\textwidth]{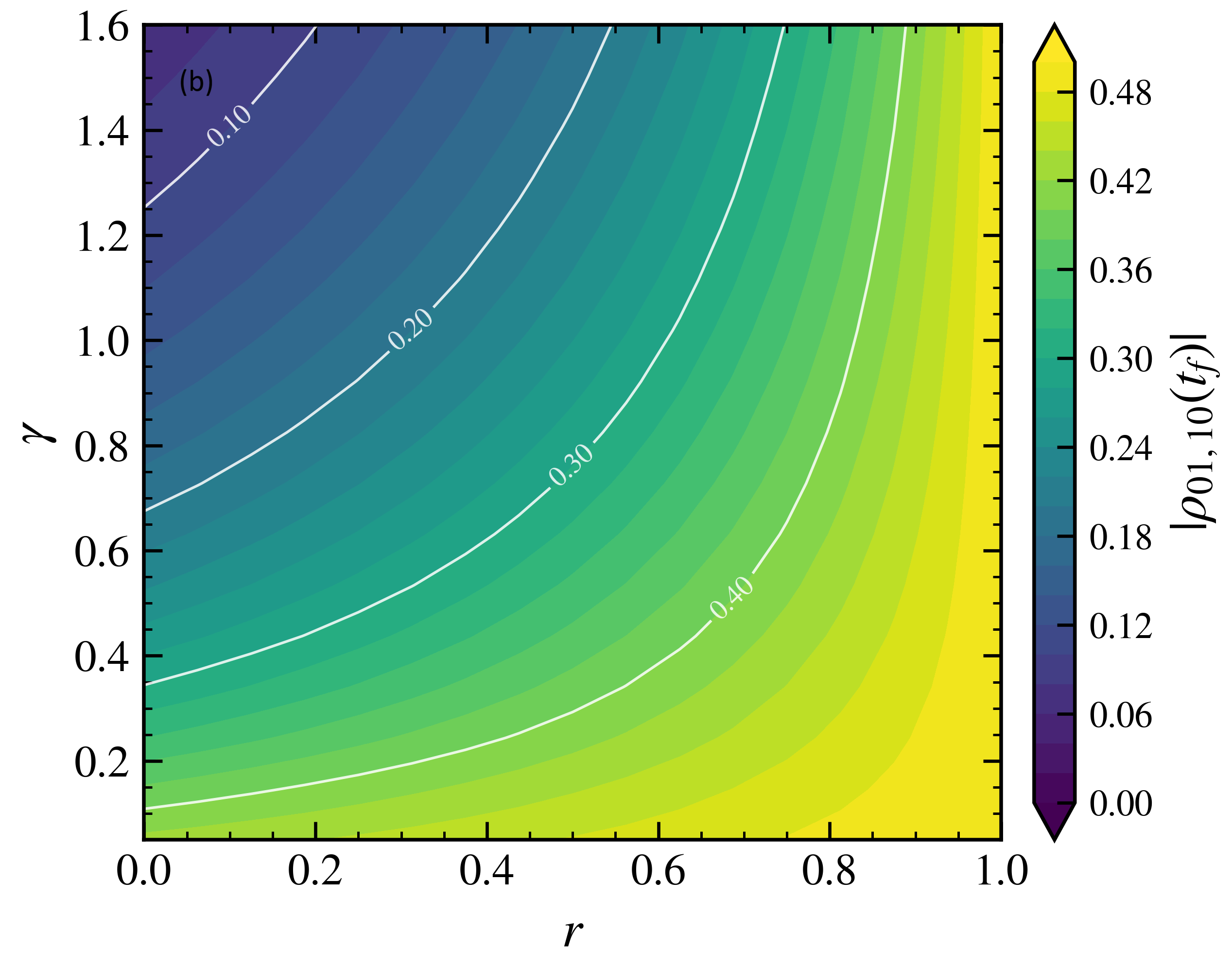}
%}

%\subfloat{
\includegraphics[width=0.4\textwidth]{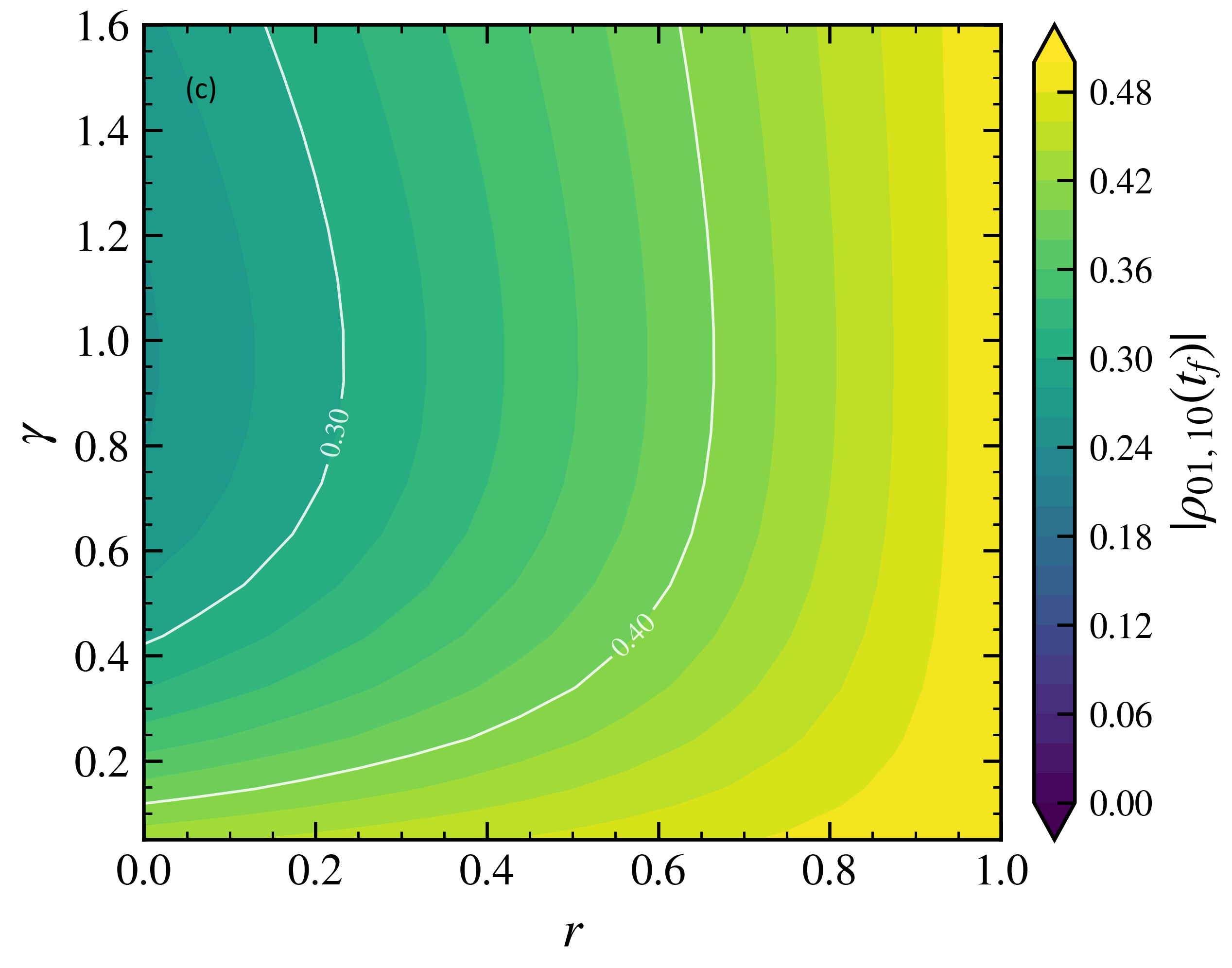}
%}
%\hfill
%\subfloat{
\includegraphics[width=0.4\textwidth]{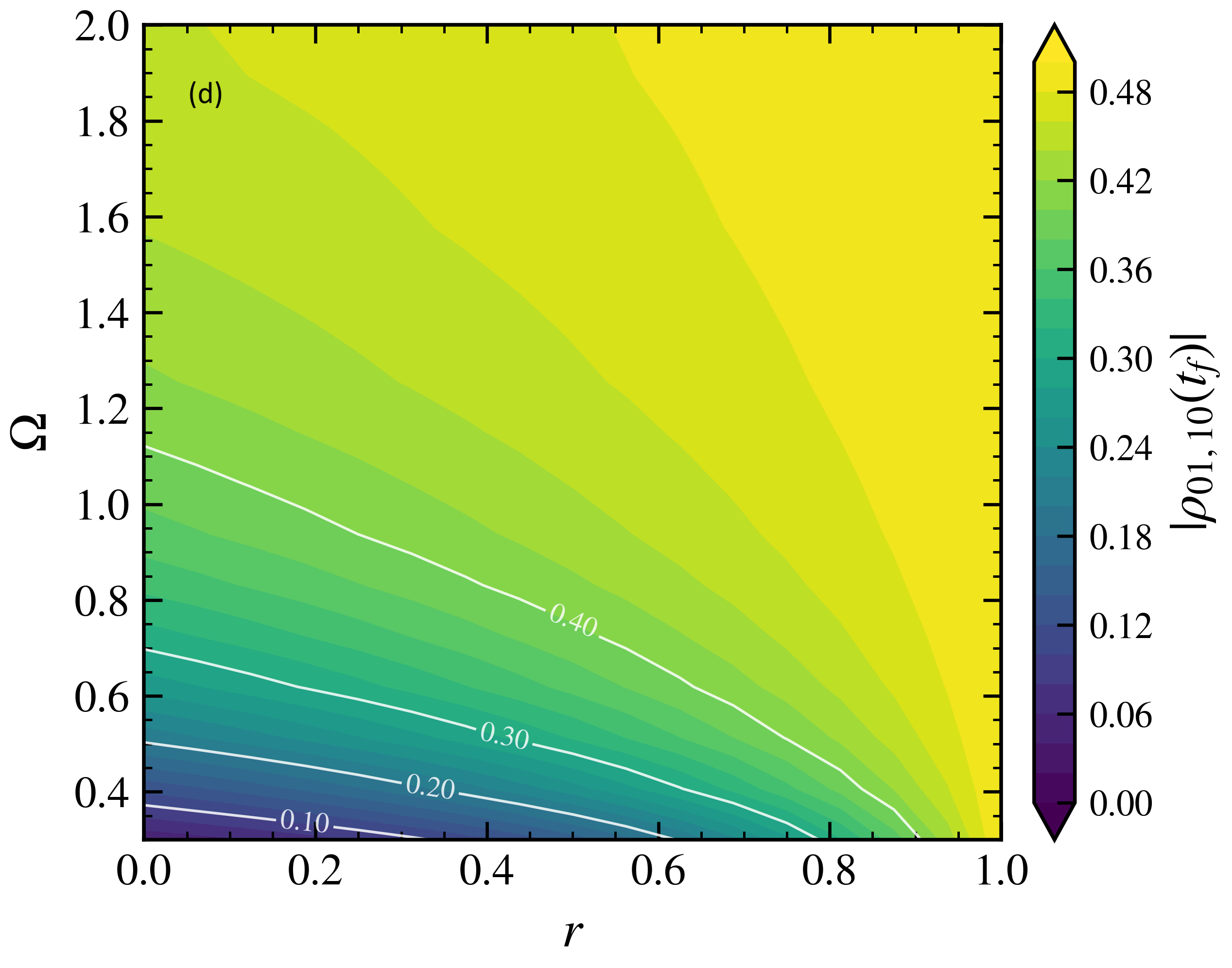}
%}
\caption{
Bath-shape dependence of the DFS protection. The 2D plots give the final coherence $|\rho_{01,10}(t_f)|$ at a time $t_f=100$ chosen with respect to Fig.\ref{fig:dfscohDrude}. For all panels, the same reorganization energy $\lambda=0.01$ is used, ensuring a consistent comparison between the different bath models.
Final coherence as a function of the bath-correlation strength $r$ and the cutoff frequency $\gamma$ : (a) Drude-Lorentz bath, (b)  Brownian oscillator (BO) bath with $\Omega_0=1$, (c) Shifted-Drude bath with $\Omega_0=1$. 
Final coherence as a function of $r$ and the oscillator frequency $\Omega_0$ : (d) Brownian oscillator (BO) bath with a fixed damping rate $\gamma=0.15$.
}
\label{fig:bathshape_heatmaps}
\end{figure*}

We next investigate how the shape of the spectral density influences the robustness of the DFS. Figure~\ref{fig:bathshape_heatmaps} presents phase diagrams of the final coherence at $t_f=100$ as a function of the bath-correlation parameter $r$ and of a dominant spectral parameter. 

(a) \textit{Influence}  \textit{of} $\gamma$.  Panels ~\ref{fig:bathshape_heatmaps}(a), \ref{fig:bathshape_heatmaps}(b) and \ref{fig:bathshape_heatmaps}(c) show $|\rho_{01,10}(t_f)|$ for the DL, BO and SDL baths in the $(r,\gamma)$ plane. In the DL case, the coherence increases monotonically with both the bath-correlation strength $r$ and the cutoff frequency $\gamma$. As expected, increasing $r$ progressively suppresses the differential noise $J_D^\beta(\omega)$ and drives the system toward the decoherence-free limit when $J_D^\beta(\omega)=0$. Larger values of $\gamma$ broaden the Drude spectrum as illustrated in Fig.\ref{fig:spectraldensities}. This reduces the effective weight at low frequencies, leading to weaker decoherence and enhanced coherence preservation. In the BO and SDL cases, the coherence again increases with $r$ as expected. In contrast to the  DL bath (panel (a)), the dependence on $\gamma$ is relatively weak and non-monotonic. The SDL bath (panel (c)), which introduces a structured spectral peak centered around a finite frequency, combines features of both the DL and BO environments. For a fixed value of $r$, the coherence is higher for smaller widths $\gamma$. In this regime the environmental mode becomes more underdamped and retains memory over longer timescales. These non-Markovian memory effects partially mitigate the loss of coherence and improve the protection offered by the DFS. 

(d) \textit{Influence}  \textit{of} $\Omega_0$. Panel~\ref{fig:bathshape_heatmaps}(d) displays the dependence of the coherence in the plane $(r,\Omega_0)$ for a BO bath. The resonance of the spectral peak with the system frequency occurs at $\Omega_0=1$. The coherence increases monotonically with both parameters and reaches values close to the DFS limit for sufficiently large $\Omega_0$. This behavior originates from a progressive spectral detuning between the dominant environmental mode and the system frequency $\omega_0$. As $\Omega_0$ increases, the influence of low frequencies responsible for decoherence is reduced.

Figure~\ref{fig:bathshape_heatmaps} demonstrates that the spectral structure of the environment provides an additional control parameter that can significantly enhance coherence preservation. While the standard DL bath exhibits stronger decoherence as the cutoff frequency decreases, both the BO and SDL baths benefit from structured spectral features and non-Markovian memory effects. These results highlight the crucial interplay between correlated noise and bath spectral engineering in protecting quantum coherence.
 
%%%%%%%%%%%%%%%%%%%%%%%%%%%%%%%%%%%%%%%%%%%%%%%%%%%%%%%%%%%
\subparagraph{Asymmetric local baths.}
\label{sec:asymmetricbaths}
%%%%%%%%%%%%%%%%%%%%%%%%%%%%%%%%%%%%%%%%%%%%%%%%%%%%%%%%%%%
To go beyond symmetrical local environmental fluctuations, we consider a model in which the two qubits are coupled to a bath having the same frequency structure $J(\omega)$ but different coupling amplitudes, supplemented by weak local spectral contributions:
\begin{align}
& J_{11}(\omega)=c_1^2 J(\omega)+L_1(\omega)   \nonumber \\
& J_{22}(\omega)=c            _2^2J(\omega)+L_2(\omega) \nonumber \\
& J_{12}(\omega)=c_1c_2J(\omega).
\label{align:ModelB}
\end{align}
If the correlations originate from the same physical environment, the two qubits are affected essentially by the same modes. In this case, the differences between the two sites arise primarily from the coupling amplitudes. The common contribution $J(\omega)$ is chosen as a relatively narrow Tannor–Meier (TM) peak (Eq.(\ref{eq:TM})), while $L_1(\omega)$ and $L_2(\omega)$ describe broader local spectral backgrounds of different strengths. This model provides a frequency dependence of the correlation coefficient $r(\omega)$: correlations are strongest around the common spectral peak and weaker away from resonance. The unequal coupling strengths and local backgrounds introduce spectral asymmetry between the two baths. The local spectral densities and the transformed $J_D(\omega)$ and $J_S(\omega)$ densities are represented in Figs.\ref{fig:ModelB_1bath}(a) and \ref{fig:ModelB_1bath}(b) respectively. The operational expressions are given in Appendix \ref{sec:app_spectraldensities}. Dynamics of the coherence $|\rho_{01,10}(t)|$ simulated by T-TEDOPA and HEOM for different exchange coupling strengths $V$ are compared in Fig.\ref{fig:ModelB_1bath}(c). For $V=0$, the pure dephasing case is also estimated by the cumulant expansion denoted analytic. T-TEDOPA and HEOM involve the single differential bath $J_D^\beta(\omega)$ with the former requiring a single standard chain. 

\begin{figure*} 
\centering
\includegraphics[width=\textwidth]{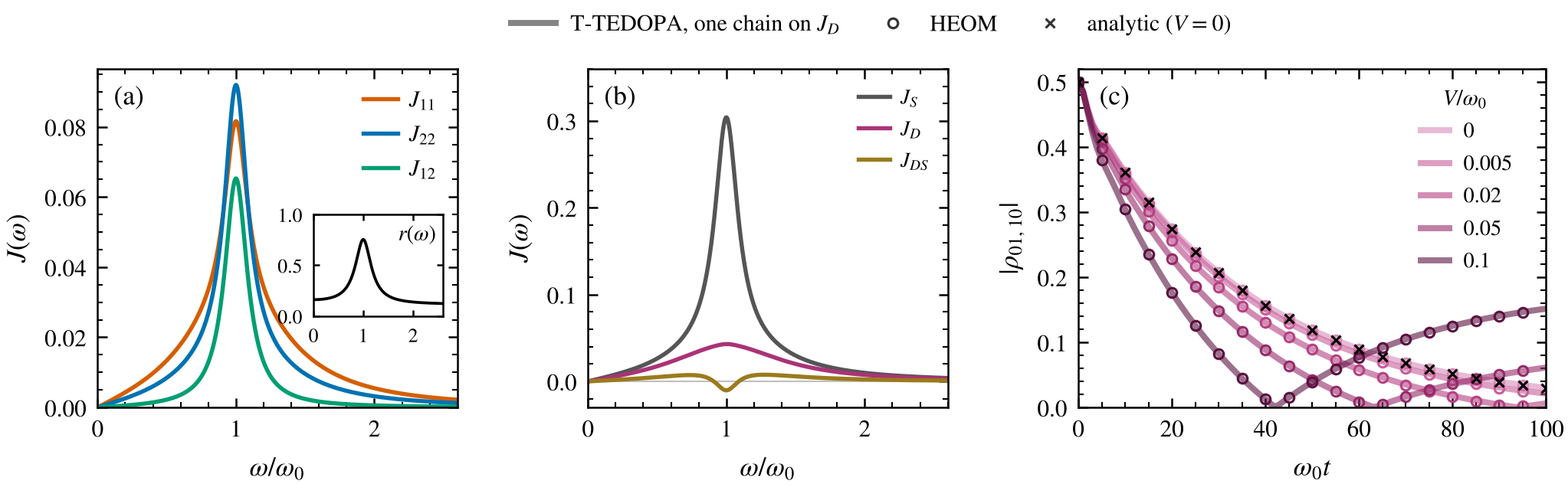}
\caption{(a) Spectral densities and frequency-dependent correlation coefficient $r(\omega)$ of the asymmetric bath model (Eqs.(\ref{align:ModelB})), (\ref{eq:C_J11J22}) and (\ref{eq:C_J12})); (b) transformed spectral densities in the differential and sum baths (Eq.(\ref{eq:BDBS})); (c) Coherence $|\rho_{01,10}(t)|$ in the single-excitation subspace, for different exchange couplings. The initial state is $|+\rangle=(|01\rangle+|10\rangle)/\sqrt{2}$.}
\label{fig:ModelB_1bath}
\end{figure*}

Starting from the symmetric eigenstate $|+\rangle=(|01\rangle+|10\rangle)/\sqrt{2}$, the coherence in the eigen-basis initially vanishes, whereas it is $\rho_{10,01}(0)=1/2$ in the product basis. The differential bath $J_{D}(\omega)$ induces transitions between the eigenstates $|+\rangle$ and $|-\rangle$, whose energy splitting is $2V$. The product basis coherence ${{\rho }_{10,01}}(t)=\left( {{P}_{+}}(t)-{{P}_{-}}(t)-\rho _{+-}^{(E)}+\rho {{_{-+}^{(E)}}_{{}}} \right)/2$ vanishes when their populations ${{P}_{+}}(t)$ and ${{P}_{-}}(t)$ become equal, provided that the relevant eigen-basis coherence contribution is zero.  The observed monotonic decrease of the first-zero time with increasing $V$ is consistent with faster bath-induced population transfer, since the transition frequency $\omega=2V$ probes the increasing part of $J_{D}^\beta(\omega)$. The subsequent revival results from the evolution of the populations of the eigenstates towards the thermal equilibrium given by $(1/2)\tanh(V/T)$.

\subsection{Dynamics Mixing the Subspaces}
%%%%%%%%%%%%%%%%%%%%%%%%%%%%%%%%%%%%%%%%%%%%%%%%%%%%%%%%%%%

\begin{figure*} 
\centering
\includegraphics[width=\textwidth]{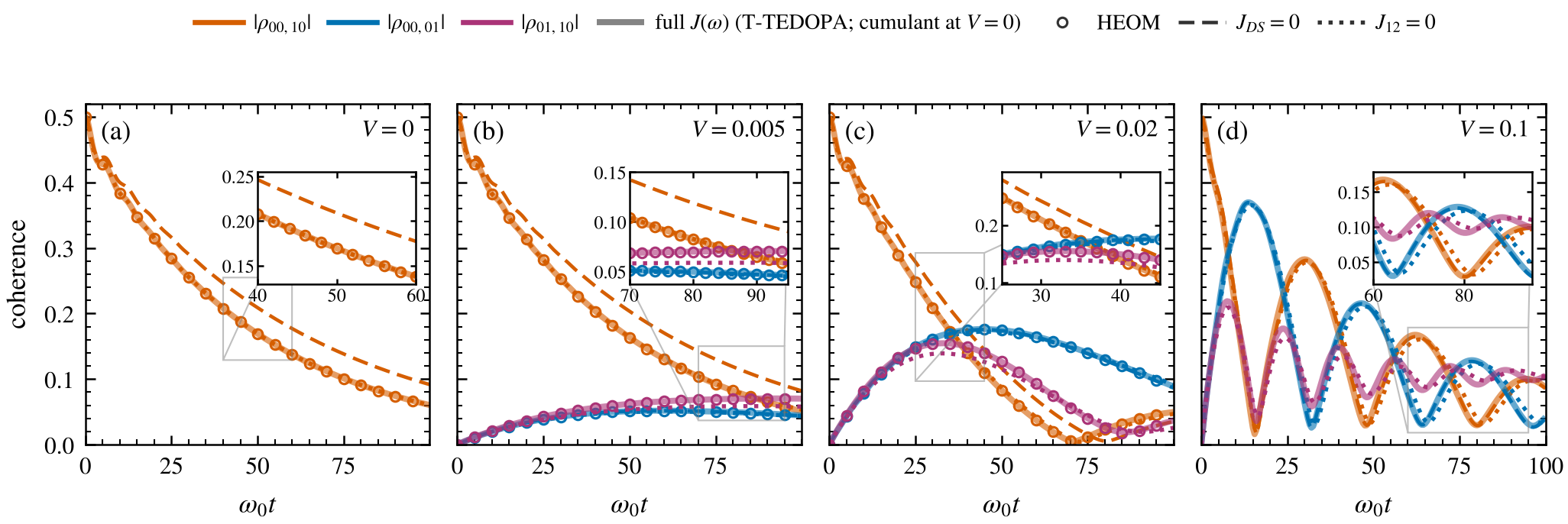}
\caption{Coherences $|\rho_{00,10}(t)|,|\rho_{00,01}(t)| $ and $|\rho_{01,10}(t)|$ with the initial superposition $(|00\rangle+|10\rangle)/\sqrt{2}$, for baths with asymmetric local spectral densities displayed in Fig.\ref{fig:ModelB_1bath}. (a) $V$ = 0, (b) $V$ = 0.005, (c) $V$ = 0.02, (d) $V$ = 0.1. Thick lines: full correlation matrix
(cumulant for $V = 0$, T-TEDOPA for $V \neq 0$); circles: HEOM; dashed: $J_{DS} = 0$; dotted: $J_{12} = 0$. Insets: zooms on the framed regions.}
\label{fig:ModelB_2baths}
\end{figure*}

\subparagraph{Exchange coupling effect.}
Dynamics mixing the subspaces is illustrated first with the asymmetric model of Sec.\ref{sec:app_spectraldensities} (Eqs.(\ref{align:ModelB}), (\ref{eq:C_J11J22}) and (\ref{eq:C_J12})). The simulation now involves the full correlation matrix $\mathbf{J}^\beta(\omega)$. HEOM is driven with the correlated equations (\ref{align:HEOMcorre}) and T-TEDOPA uses the spectral factorization (Eq.(\ref{eq:HSBTEDOPA})) requiring two chains with long-range interactions (see Appendix \ref{sec:app_TEDOPA} for another detailed example). Figure \ref{fig:ModelB_2baths} presents different coherences starting from the superposed state $(|00\rangle+|10\rangle)/\sqrt{2}$. 

(a) $|\rho_{00,10}(t)|$ is the initial coherence. Its decay  provides a particularly clear illustration of the different roles played by $J_{12}^\beta$ and $J_{DS}^\beta$. This coherence connects two states that differ only in the state of qubit 1. Consequently, in the pure-dephasing regime, the decoherence depends exclusively on the local spectral density $J_{11}^\beta(\omega)$: the contribution of $J_{12}^\beta(\omega)$ cancels exactly. In contrast, after transforming to the $B_S$ and $B_D$ bath coordinates, the same coherence involves both collective modes. Thus, $J_{DS}^\beta$ explicitly contributes to the decoherence in this  representation. As $V$ increases, the excitation becomes increasingly delocalized between the two qubits. The resulting rapid coherent exchange leads to a dynamical averaging of the local environmental fluctuations, thereby reducing the sensitivity of the coherence $\rho_{00,10}$ to the bath asymmetry encoded in $J_{DS}^\beta$.

(b) $|\rho_{00,01}(t)|$ is formed by the exchange coupling when $V\neq 0$. This coherence connects states that differ only in the state of qubit 2. Without exchange, its pure-dephasing dynamics is governed by $J_{22}^\beta(\omega)$, and is therefore independent of $J_{12}^\beta(\omega)$.
When $V \neq 0$, the mixing between $|10\rangle$ and $|01\rangle$ makes the coherence sensitive to the correlations between the two baths. Thus, $J_{12}^\beta(\omega)$ affects the dynamics indirectly through exchange-induced mixing.% and the resulting interference between the two eigen states.

(c) $|\rho_{01,10}(t)|$ results from the variation of the populations of the eigenstates $P_{+}$ and $P_{-}$ governed exclusively by $J_{D}^\beta$ that depends on $J_{12}^\beta$. When $V \neq 0$, the mixing of $|01\rangle$ and $|10\rangle$ can introduce an indirect sensitivity to $J_{12}^\beta$. The effect is weak and increases with $V$ as seen in Fig.\ref{fig:ModelB_2baths}.

\begin{figure}
  \centering
  \includegraphics[width=\columnwidth]{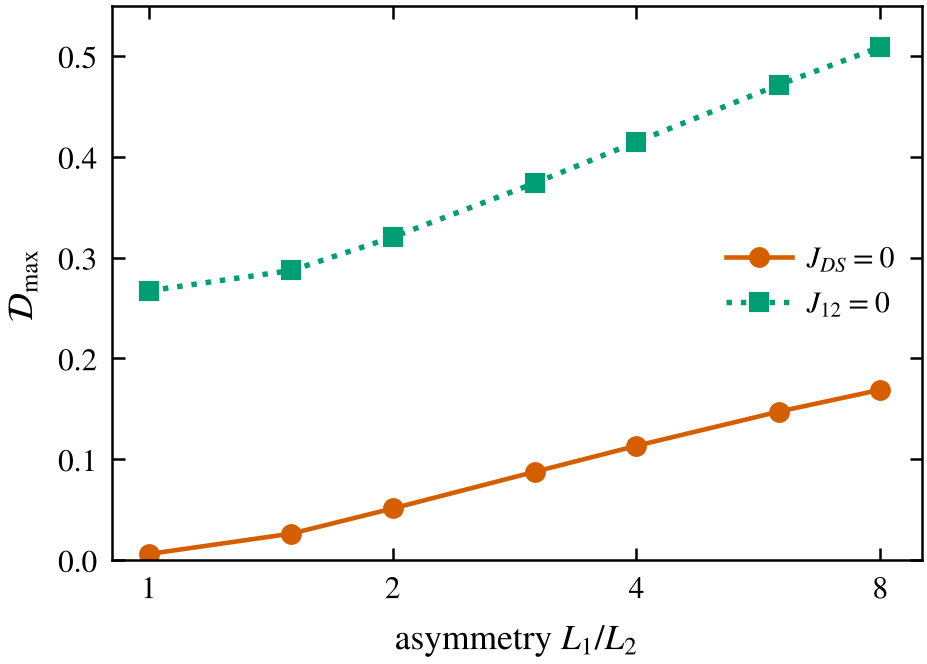}
\caption{Influence of the asymmetry of the local backgrounds of model (\ref{align:ModelB}). $L_1/L_2$ is varied at fixed
$L_1+L_2$, so that $J_{12}^\beta$, $J_D^\beta$ and $J_S^\beta$ do not change and only $J_{DS}^\beta$ varies: maximal trace distance $\mathcal D_{\max}$ (Eq.~(\ref{eq:Dmax})) between the exact two-qubit state   and the state obtained with $J_{DS}^\beta=0$ (circles) or $J_{12}^\beta=0$ (squares), as a function of $L_1/L_2$. $J_{DS}^\beta=0$: $J_{11}^\beta$ and $J_{22}^\beta$ replaced by their mean and $J_{12}^\beta$ unchanged so that $J_D^\beta$ and $J_S^\beta$ retain their initial values; $J_{12}^\beta=0$: independent baths with the actual $J_{11}^\beta$ and $J_{22}^\beta$. All states are computed at $V=0$ with the cumulant expansion, initial state $|\Psi(0)\rangle=(|00\rangle+|01\rangle+|10\rangle+|11\rangle)/2$, $0\le t\le100$, $T=0.25$.   $L_1/L_2=2$ corresponds to Eqs.~(\ref{eq:C_J11J22})-(\ref{eq:C_J12}).}
\label{fig:asym}
\end{figure}

To quantify the asymmetry between the two baths, we vary the ratio $L_1/L_2$ of the local backgrounds in Eq.~(\ref{align:ModelB}) while keeping their mean
$(L_1+L_2)/2$ fixed, so that $J_{12}^\beta$, $J_D^\beta$ and $J_S^\beta$ are the same for all ratios and only $J_{DS}^\beta$ changes. $L_1/L_2=2$ corresponds to Eqs.~(\ref{eq:C_J11J22})-(\ref{eq:C_J12}). Starting from
$|\Psi(0)\rangle=(|00\rangle+|01\rangle+|10\rangle+|11\rangle)/2$, which gives rise to all the coherences,
we compute at $V=0$ with the cumulant expansion, the exact
state $\rho(t)$ and the approximate state $\sigma(t)$ obtained either with
$J_{DS}^\beta=0$ ($J_{11}^\beta$ and $J_{22}^\beta$ replaced by their mean and $J_{12}^\beta$ unchanged so that $J_D^\beta$ and $J_S^\beta$ retain their initial values) or with $J_{12}^\beta=0$
(independent baths with the actual $J_{11}^\beta$ and $J_{22}^\beta$), and their maximal trace distance
\begin{equation}
  \mathcal D_{\max}=\max_{0\le t\le100}\tfrac12\,\mathrm{Tr}\,|\rho(t)-\sigma(t)|,
  \label{eq:Dmax}
\end{equation}
which vanishes for identical states and equals 1 for perfectly distinguishable ones. Figure~\ref{fig:asym} shows that the error of the $J_{DS}^\beta=0$ approximation grows steadily with the asymmetry, from $\mathcal D_{\max}=0.006$ for identical backgrounds to $0.05$ for $L_1/L_2=2$ and
$0.17$ for $L_1/L_2=8$. It does not vanish for $L_1=L_2$, because the common mode still gives
$J_{DS}^\beta=(c_1^2-c_2^2)J^\beta\neq0$. Neglecting $J_{DS}^\beta$ is therefore justified only for nearly symmetric baths.
Setting $J_{12}^\beta=0$ gives a much larger error for all ratios ($0.27$--$0.51$), since this corresponds to independent baths with $r=0$ destroying the protection of the  coherence.
 
\subparagraph{Driven qubits: spin locking.}
This is a standard protocol to probe the noise spectrum of qubits \cite{Viola2020}. Each qubit is driven by a resonant field and prepared along the direction of this field. In the frame rotating with the field
and without exchange, the system Hamiltonian is
\begin{equation}
  H_S=\frac{\Omega}{2}\left(X_1+X_2\right),
  \label{eq:spinlock}
\end{equation}
where $\Omega$ is the Rabi frequency, and the coupling to the baths is unchanged,
$H_{SB}=Z_1B_1+Z_2B_2$. The initial state $|\psi(0)\rangle=|+_x\rangle_1|+_x\rangle_2=|{+_x}\,{+_x}\rangle$ with $X_j|{+_x}\rangle_j=|{+_x}\rangle_j$, is an
eigenstate of $H_S$. Without the baths, the polarizations $\langle\sigma_x^{(j)}\rangle$ would remain locked at~1.
 
The baths now act differently than in the pure dephasing case. In the eigen basis of $H_S$, the
dressed states $|{+x}\rangle_j$ and $|{-x}\rangle_j$ of each qubit are separated by the energy $\Omega$,
and the coupling operator $Z_j$ flips $|{+x}\rangle_j\leftrightarrow|{-x}\rangle_j$. The noise thus
induces transitions between the dressed states by exchanging an energy $\Omega$ with the bath, and the qubit~$j$ mainly probes its spectral density at $\omega\simeq\Omega$. Changing the Rabi frequency therefore selects the part of the spectrum seen by the qubits. The polarizations decay from~1 and relax towards the thermal value $\langle\sigma_x^{(j)}\rangle=-\tanh(\Omega/2T)$, which favors the lower dressed state $|{-x}\rangle_j$.
 
To make the frequency dependence of the correlation $J_{12}^\beta(\Omega)$ visible, we use a more asymmetric version of the model of Eqs.(\ref{align:ModelB}), with $c_1=1$, $c_2=2$. The expression of the common mode and of the broad local backgrounds are given in Eqs.(\ref{eq:spinlockJ}) and (\ref{eq:spinlockL1L2}). As shown in Fig.~\ref{fig:spinlock}(a), the cross term $J_{DS}^\beta=J_{11}^\beta-J_{22}^\beta$ changes sign with frequency. It is positive on the backgrounds, where $J_{11}^\beta$ is larger, and strongly negative at the common peak, where $J_{22}^\beta$ dominates. We choose two Rabi frequencies on each side of
this change: $\Omega=0.5$ probes the backgrounds and $\Omega=1$ probes the common peak.
 
Figures~\ref{fig:spinlock}(b) and \ref{fig:spinlock}(c) show the polarizations computed with T-TEDOPA (convergence with respect to the $A_D$ (Eq.(\ref{eq:AD})) and $A_C$ (Eq.(\ref{eq:AC})) factorizations has been verified, see details of the chain representations in Appendix \ref{sec:app_TEDOPA}). With the full correlation matrix, the two qubits relax differently: qubit~1 relaxes faster for $\Omega=0.5$ and qubit~2 for $\Omega=1$, following the sign of $J_{DS}^\beta(\Omega)$. For $\Omega=1$, the narrow common mode is probed at resonance. Its memory time ($\sim10$) is comparable to the relaxation time, and $\langle\sigma_x^{(2)}\rangle$ shows a non-Markovian revival near $t\simeq20$.
 
Both approximations fail by up to $\simeq0.2$ on $\langle\sigma_x^{(j)}\rangle$, for different
reasons. With $J_{DS}^\beta=0$, both qubits see the same mean density; since the field and the initial
state are symmetric, the two polarizations become identical and the individuality of the qubits is
lost. With $J_{12}^\beta=0$, the local densities are correct, but the bath-mediated coupling between the
qubits is lost, and the dynamics, including the revival, is not reproduced. Spin locking thus provides a case where the frequency dependence of the bath correlations directly controls a measurable quantity, and where the full correlated treatment is required.

\begin{figure*} 
  \centering
  \includegraphics[width=\textwidth]{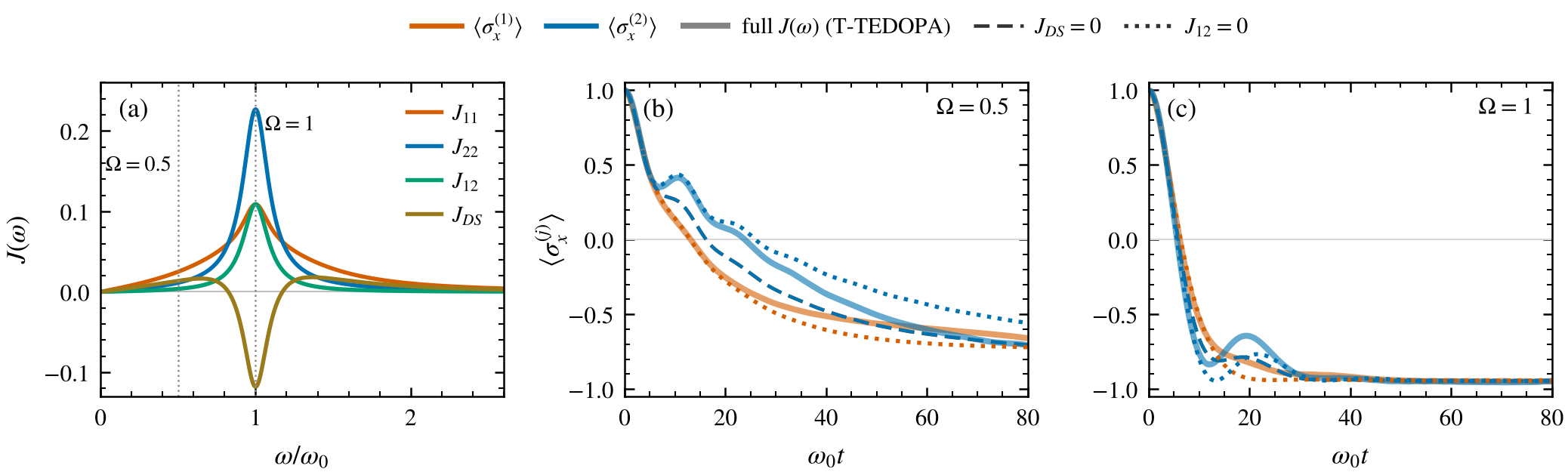}
  \caption{Spin locking of two qubits driven by a resonant field,
$H_S=(\Omega/2)(X_1+X_2)$ (Eq.~(\ref{eq:spinlock})), $V=0$, initial state $|{+x}\,{+x}\rangle$, $T=0.25$.
(a) Spectral densities $J_{11}^\beta$, $J_{22}^\beta$, $J_{12}^\beta$ of model (\ref{align:ModelB}) with $c_1=1$, $c_2=2$ and the common mode and backgrounds given in (Eqs.(\ref{eq:spinlockJ}) and (\ref{eq:spinlockL1L2})), and $J_{DS}^\beta=J_{11}^\beta-J_{22}^\beta$; the dotted lines indicate the two driving frequencies. (b) $\Omega=0.5$ and (c) $\Omega=1$: locked polarizations
$\langle\sigma_x^{(1)}\rangle$ and $\langle\sigma_x^{(2)}\rangle$. Thick lines: full correlation matrix (T-TEDOPA; see Appendix D); dashed: $J_{DS}^\beta=0$ (identical for the two qubits); dotted: $J_{12}^\beta=0$ (two independent standard chains).}
\label{fig:spinlock}
  \label{fig:spinlock}
\end{figure*}

%==========================================================
\section{Concluding Remarks}
%==========================================================

In this work, we have investigated how correlations between environmental fluctuations affect the dynamics of a two-qubit system longitudinally interacting with two bosonic baths. Our central aim was to identify which information about the correlated environment is actually required to describe the system dynamics, and how this information can be efficiently represented in numerical simulations.

A first important result is that the relevant environmental description depends on the system subspace explored by the dynamics. Within the single-excitation subspace, the environmental influence is entirely determined by the differential spectral density $J_{D}^\beta(\omega)$. This provides an exact reduction to a single effective bath, independently of the strength of the bath correlations and of the symmetry of the local spectral densities. In this setting, a frequency-dependent diagonalization of the full spectral-density matrix is unnecessary. This reduction also provides a natural framework for examining decoherence-free dynamics and clarifying the respective roles of perfect bath correlations and local bath symmetry. In particular, perfect correlations alone do not guarantee decoherence-free behavior when the local couplings or spectral densities are asymmetric.

When coherences between different excitation subspaces are considered, the situation changes significantly. Both collective sum and differential bath coordinates contribute, and the reduced description based solely on $J_{D}^\beta(\omega)$ is no longer sufficient. Our analysis highlights the importance of the cross-correlation $J_{DS}^\beta(\omega)=J_{11}^\beta(\omega)-J_{22}^\beta(\omega)$, which is directly related to the asymmetry between the local bath spectra. In the general case, this also leads to frequency-dependent eigenvectors of the spectral-density matrix, so that the identification of independent environmental channels cannot necessarily be achieved through a single, frequency-independent transformation.

These observations establish a direct connection between the physical structure of the system dynamics and the appropriate representation of the environment. They also raise important questions for the numerical treatment of correlated baths. Through illustrative examples based on HEOM and T-TEDOPA, we have examined how the choice of different representations of the spectral-density matrix becomes relevant when constructing effective independent channels and assessing the efficiency of chain mappings.

Beyond the specific two-qubit model considered here, the concepts introduced in this work are expected to be relevant to a broad class of interacting quantum systems, including excitonic aggregates, molecular dimers, spin qubits, and solid-state defect centers coupled to non-equivalent environments. More generally, our results highlight that the spectral symmetry of the environment can serve as a design principle for engineering robust collective quantum states and preserving coherence in realistic quantum devices.

Future work could exploit distance-dependent bath correlations, engineered reservoir architectures,
and multi-qubit extensions to turn these mechanisms into practical routes toward environment-assisted quantum protection.

\section{Acknowledgments}
AWC acknowledges support from ANR project Radpolimer (ANR-22-CE30-0033). BLD acknowledges support from US National Science Foundation (NSF) under award nos. CHE-2542456.

\section{Data Availability}
The data that support this study are available
on request from the authors.

\appendix
%\section{Correlations functions}

%\textcolor{red}{This has to be modified with the right paramters}

%\begin{figure*}
%\centering
%\includegraphics[width=\textwidth]{Fig_correlation_drude_Re_Im_abs.png}
%\caption{Correlations functions for Drude-Lorentz density}
%\end{figure*}

%\begin{figure*}
%\centering
%\includegraphics[width=\textwidth]{Fig_correlation_bo_Re_Im_abs.png}
%\caption{Correlations functions for BO density}
%\end{figure*}

%\section{Interqubit interactions J}

%\textcolor{red}{This has to be modified with the right paramters}

%\begin{figure*}
%\centering

%\includegraphics[width=0.9\textwidth]{Fig_coh_conc_BO_J01.png}
%\caption{Coherence and concurence for interqubit interaction J = 0.1}
%\end{figure*}

%\begin{figure*}
%\centering
%\includegraphics[width=0.9\textwidth]{Fig_coh_conc_BO_J02.png}
%\caption{Coherence and concurence for interqubit interaction J=0.2.}
%\end{figure*}

\appendix
%\justifying

%%%%%%%%%%%%%%%%%%%%%%%%%%%%%%%%%%%%%%%%%%%%%%%%%%%%%%%%%%%
\section{Structured Spectral Environments}
\label{sec:app_spectraldensities}
%%%%%%%%%%%%%%%%%%%%%%%%%%%%%%%%%%%%%%%%%%%%%%%%%%%%%%%%%%%

(a) \emph{Drude-Lorentz} The Drude-Lorentz spectral density (DL) is:
\begin{equation}
J_{DL}(\omega) = \frac{2\lambda\gamma\omega}{\omega^2+\gamma^2
}.
\label{eq:Drude}
\end{equation}
The reorganization energy $\lambda$ does not depend on $\gamma$. For large $\gamma$, Eq.~(\ref{eq:Drude}) approaches a broadband Markovian reservoir, while smaller $\gamma$ induces increasing memory effects. The Drude bath therefore provides a controlled interpolation between nearly Markovian and moderately non-Markovian regimes.

%%%%%%%%%%%%%%%%%%%%%%%%%%%%%%%%%%%%%%%%%%%%%%%%%%%%%%%%%%%
%\subsection{Shifted Drude bath}
%%%%%%%%%%%%%%%%%%%%%%%%%%%%%%%%%%%%%%%%%%%%%%%%%%%%%%%%%%%

(b) \emph{Shifted Drude-Lorentz} The normalized shifted Drude-Lorentz (SDL) spectrum allows to simulate frequency-selective environmental effects:
\begin{equation}
J_{SDL}^{{}}(\omega )=\lambda \gamma \omega \left[ \frac{1}{{{(\omega -\Omega_0 )}^{2}}+{{\gamma }^{2}}}+\frac{1}{{{(\omega +\Omega_0 )}^{2}}+{{\gamma }^{2}}} \right],
\label{eq:ShiftedDrude}
\end{equation}
where $\Omega_0$ is the central frequency and the renormalization energy is $\lambda$. As seen in Fig.~\ref{fig:spectraldensities}, this bath concentrates spectral weight near $\omega=\Omega_0$, allowing one to tune the environment into or out of resonance with the qubit dynamics. A Markovian regime requires
\begin{equation}
 \gamma >> \Omega_0.
 \label{eq:conventionMarkovbis}
\end{equation}

%%%%%%%%%%%%%%%%%%%%%%%%%%%%%%%%%%%%%%%%%%%%%%%%%%%%%%%%%%%
%\subsection{Underdamped Brownian oscillator bath}
%%%%%%%%%%%%%%%%%%%%%%%%%%%%%%%%%%%%%%%%%%%%%%%%%%%%%%%%%%%

(c) \emph{Brownian Oscillator} To access strongly non-Markovian dynamics, we use an underdamped Brownian oscillator (BO) spectral density,
\begin{equation}
J_{BO}(\omega)
=
\frac{
2\lambda\gamma\Omega_0^2\omega
}{
(\omega^2-\Omega_0^2)^2
+
\gamma^2\omega^2
}.
\label{eq:BO}
\end{equation}
The reorganization energy $\lambda$ does not depend on $\gamma$ or $\Omega_0$. Unlike the broad Drude spectrum,
Eq.~(\ref{eq:BO}) contains long-lived environmental modes centered around $\Omega_0$. As shown in Fig.~\ref{fig:spectraldensities}, this spectrum is sharply peaked and supports pronounced memory effects, which can induce coherence revivals and information backflow. This model provides a natural testbed for studying whether non-Markovian memory can dynamically reinforce DFS protection.

%%%%%%%%%%%%%%%%%%%%%%%%%%%%%%%%%%%%%%%%%%%%%%%%%%%%%%%%%%%
%\subsection{Meier-Tannor spectral density}
%%%%%%%%%%%%%%%%%%%%%%%%%%%%%%%%%%%%%%%%%%%%%%%%%%%%%%%%%%%

(d) \emph{Tannor-Meier} Structured environments are often simulated by Tannor-Meier (TM) spectral densities with asymmetrical Lorentzian profiles \cite{Meier1999}
\begin{equation}
J_{TM}(\omega)
=
\frac{
p \omega
}{
[(\omega-\Omega_0)^2+\Gamma_0^2][(\omega+\Omega_0)^2+\Gamma_0^2]
}.
\label{eq:TM}
\end{equation}
This Lorentzian function may be expressed by a $J_{BO}$ expression (Eq.(\ref{eq:BO})) when $\Gamma_0 < \Omega_0$. The renormalization energy is $\lambda = p/(2\Gamma_0\Omega_0^2)$. 

(e) \emph{Asymmetric local densities} The resulting local spectral densities used in Sec.\ref{sec:asymmetricbaths} (Eq.(\ref{align:ModelB})) are  written as the sum of two TM functions:
\begin{align}
J_{11}(\omega) &= J_{\rm TM}(\omega;\,2.181802\times10^{-3},\,1.0,\,0.1) \nonumber\\
&+J_{\rm TM}(\omega;\,2.890480\times10^{-2},\,1.0,\,0.5) \nonumber\\
J_{22}(\omega) &= J_{\rm TM}(\omega;\,3.141795\times10^{-3},\,1.0,\,0.1)\nonumber\\
&+J_{\rm TM}(\omega;\,1.445240\times10^{-2},\,1.0,\,0.5).
\label{eq:C_J11J22}
\end{align}
 The $J_{12}(\omega)$ density is fitted by a single TM function:
\begin{equation}
J_{12}(\omega) = J_{\rm TM}(\omega;\,2.618162\times10^{-3},\,1.0,\,0.1) 
\label{eq:C_J12}
\end{equation}

(f) \emph{Spin-locking model} The model is that of Eq.(\ref{align:ModelB}) with constant coefficients $c_1=1$ and $c_2=2$. The narrow common mode is
\begin{equation}
  J(\omega)=J_{TM}(\omega;2.181802\times10^{-3},1,0.1),
\label{eq:spinlockJ}  
\end{equation}
and the broad local backgrounds with $L_1=6L_2$ are:
\begin{equation}
  \begin{aligned}
    L_1(\omega)&=J_{TM}(\omega;5.780959\times10^{-2},1,0.5),\\
    L_2(\omega)&=J_{TM}(\omega;9.634932\times10^{-3},1,0.5).
  \end{aligned}
\label{eq:spinlockL1L2} 
\end{equation}

%***************************************************
\section{Lindblad formalism}
\label{sec:app_Lindblad}
%***************************************************
In the fast-bath weak-coupling limit, the bath correlation functions become local in time and the reduced density matrix obeys a correlated Lindblad master equation,
\begin{equation}
\dot{\rho}
=
\mathcal{L}_S\rho
+
\sum_{i,j=1}^2
\Gamma_{ij}
\left(
Z^{(i)} \rho Z^{(j)}
-
\frac12
\left\{
Z^{(i)} Z^{(j)},\rho
\right\}
\right),
\label{eq:lindblad_correlated}
\end{equation}
where $\mathcal{L}_S\centerdot=-\frac{i}{\hbar}[H_S,\centerdot]$ and $\Gamma_{ij}$ are effective dephasing rates. For identical correlated environments, it is convenient to rewrite the dissipator in the collective/differential basis introduced in Sec.\ref{sec:two-qubits} (Eq.(\ref{eq:BDBS})), the Lindblad equation then becomes
\begin{equation}
\dot{\rho}
=
\mathcal{L}_S\rho
+
\Gamma_+
\mathcal D[S_+]\rho
+
\Gamma_-
\mathcal D[S_-]\rho,
\label{eq:lindblad_pm}
\end{equation}
with
\begin{equation}
\mathcal D[L]\rho
=
L\rho L^\dagger
-
\frac12
\left\{
L^\dagger L,\rho
\right\}.
\label{eq:dissipator}
\end{equation}

We consider the decoherence decay $|\rho_{01,10}(t)|$ of the Bell state in the DFS for the pure dephasing model when $r\neq1$. The system-bath interaction is then mediated by the antisymmetric operator $S_-=({Z_1-Z_2})/{\sqrt{2}}$ and the corresponding differential collective bath with spectral density $\Lambda_-(\omega)$ (Eq.(\ref{align:J+J-})) and renormalization energy $\lambda_-$. As the two states $|01 \rangle$ and $|10 \rangle$ are eigenstates of $S_-$, the decay rates depend on the square of the difference of the eigenvalues $\Delta s = 2 \sqrt{2}$. A similar factor occurs in the cumulant expression. The decay rate of the Bell state is thus given by:
\begin{equation}
\Gamma_{01,10} = (\Delta s)^2 \Gamma_-
\label{eq:gammaBell}
\end{equation}
This expression explicitly separates the system contribution, through $(\Delta s)^2$, from the bath contribution, given by the zero-frequency limit of the thermal spectral density. For the three spectral densities considered in this work (Drude, shifted Drude and Brownian Oscillator) (see Fig.\ref{fig:spectraldensities} and Fig.\ref{fig:dfscohDrude}), the analytical $\Gamma_-$ rates are
\begin{equation}
\Gamma _{-}^{D}=\frac{2\lambda_- T}{\gamma },
\label{eq:GammaD_m}
\end{equation}
\begin{equation}
\Gamma _{-}^{SDL}=\frac{2\lambda_- \gamma T}{({{\Omega }^{2}}+{{\gamma }^{2}})}, 
\label{eq:GammaSD_m}
\end{equation}
and
\begin{equation}
\Gamma _{-}^{BO}=\frac{2\lambda_- \gamma T}{{{\Omega }^{2}}} \label{eq:GammaBO_m}   
\end{equation}
where $\gamma$ denotes the spectral width or bath cutoff frequency controlling the environmental memory time.

%% ---------------------------------------------------------------------------
%% Appendix C: frequency-dependent decorrelation with T-TEDOPA, comparison with HEOM
%% Figures: fig_appC.pdf (dynamics), fig_appC_densities.pdf, fig_appC_couplings.pdf (chain structure)
%% Equation numbers refer to the current manuscript: (11) J12, (12) |+->, (14) J_X,
%% (16)-(21) U(w), Lambda_pm, (22)-(24) S_pm, eta_pm, Lambda^eff_pm, (25)-(27) r = 1,
%% (47) cumulant, (49) exponential expansion, (51) correlated HEOM,
%% (52)-(55) T-TEDOPA, (A4) BO, (A5) TM.  Replace \ref{sec:tedopa} by the label of Sec. V.C.
%% ---------------------------------------------------------------------------
%%%%%%%%%%%%%%%%%%%%%%%%%%%%%%%%%%%%%%%%%%%%%%%%%%%%%%%%%%%
\section{Cumulant expression in the pure dephasing case}
\label{subsec:cumulant}
%%%%%%%%%%%%%%%%%%%%%%%%%%%%%%%%%%%%%%%%%%%%%%%%%%%%%%%%%%
For Gaussian baths, the reduced density matrix in interaction representation is exactly expressed with the cumulant expansion at the second order
\begin{equation}
{{\tilde{\rho }}}(t)={\mathcal{T}_{+}}{{e}^{\int_{0}^{t}{d\tau \int_{0}^{\tau }{ds{{K}^{(2)}}(\tau ,s)}}}}{{\tilde{\rho }}}(0) 
\label{eq:cumulantexpansion}
\end{equation}
where 
\begin{equation}
{{K}^{(2)}}(t,t')\centerdot =-\frac{1}{{{\hbar }^{2}}}T{{r}_{B}}\left[ {{H}_{SB}}(t),\left[ {{H}_{SB}}(t'),\centerdot \rho _{B}^{eq} \right]\text{ } \right]
\label{eq:cumulantorder2}
\end{equation}
and $\mathcal{T}_{+}$ is the time ordering operator.
As the system-bath coupling operator commutes with $H_S$ in the pure dephasing case, they are constant in the interaction representation, and Eq.(\ref{eq:cumulantorder2}) becomes in the two-bath case:
\begin{equation}
{{K}^{(2)}}(t,t')\centerdot =-\frac{1}{{{\hbar }^{2}}}\sum\nolimits_{i,j=1}^{2}{{{C}_{ij}}(t-t')}\left[ {{Z}_{i}},\left[ {{Z}_{j}},\centerdot  \right]
\right] 
\label{eq:cumulantpuredephasing}
\end{equation}
Projecting to get the matrix element $\rho_{mn}$ with $|m\rangle=|01\rangle $ and $|n\rangle=|10\rangle$, the system operators reveal their eigenvalues ${{Z}_{\alpha }}|m\rangle =z_{\alpha }^{(m)}|m\rangle $. One finally obtains in the initial representation:
\begin{equation}
 \rho_{mn}(t)=\rho_{mn}(0)e^{-\Gamma_{mn}(t)}
\label{eq:rhomn}
\end{equation}
with
\begin{align}
 {{\Gamma }_{mn}}(t)=\sum\limits_{ij}{\Delta {{z}_{i}}}\Delta {{z}_{j}}\int_{0}^{t}{d}\tau \int_{0}^{\tau }{d}{\tau }'{{C}_{ij}}({\tau }') \nonumber \\
 =4\int_0^t d\tau\int_0^\tau d\tau'\Big[C_{11}(\tau')+C_{22}(\tau')-2C_{12}(\tau')\Big]
\label{eq:gammamn}   
\end{align}
where $\Delta {{z}_{j}}=z_j^{(m)}-z_j^{(n)}$ is the difference of the eigenvalues of the $Z_j$ operator. The correlator ${{C}_{DD}}(t)=4[{{C}_{11}}(t)+{{C}_{22}}(t)-2{{C}_{12}}(t)]$ in Eq.(\ref{eq:gammamn}) corresponds to the correlation of the differential noise $B_D(t)=(B_1(t)-B_2(t))$. In the frequency domain, one obtains the generalization of the well-known decoherence function for a single bath \cite{Breuer2002}:
\begin{equation}
\Gamma_{mn} (t)=\frac{4}{\pi }\int_{0}^{\infty }{d}\omega {{J}_{D}}(\omega )\coth \left( \frac{\beta \omega }{2} \right)\frac{1-\cos (\omega t)}{{{\omega }^{2}}}
\label{eq:gammamnfrequency}
\end{equation}
where ${J}_{D}$ is the differential spectral density (Eq.(\ref{eq:JD})).

%The two methods use $J_{12}(\omega)$ differently. T-TEDOPA samples $\mathbf{J}^\beta(\omega)$ on a frequency grid and diagonalizes it at each frequency. No fit of $J_{12}$ is needed.  HEOM requires the exponential expansion (Eq.(\ref{eq:expansionCij})) of each correlation function $C_{lm}(t)$, hence a representation of $J_{12}$ by TM functions. Since $\sqrt{J_{11}J_{22}}$ has two maxima, near $\Omega_{0,1}$ and $\Omega_{0,2}$, two TM functions are used:
%\begin{align} J_{12}^{\rm fit}(\omega)=r\big[J_{\rm TM}(\omega;\,4.3764\times10^{-3},\,1.0370732,\,0.23150013) \nonumber\\
%+J_{\rm TM}(\omega;\,6.00329\times10^{-3},\,1.43777339,\,0.23120072)\big].
%\label{eq:C_J12fit}
%\end{align}

\section{T-TEDOPA with frequency-dependent decorrelation  }
\label{sec:app_TEDOPA}

This appendix illustrates the T-TEDOPA treatment of Sec.~\ref{sec:TEDOPA} for two cases based on a model similar to that in Sec.~\ref{sec:asymmetricbaths} where the two local spectral densities are the sum of a common local density and different large backgrounds, so that the transformation $\mathbf{U}(\omega)$ diagonalizing $\mathbf{J}^\beta(\omega)$ (Eq.(\ref{eq:diagUomega})) varies with the frequency. The local densities are:
\begin{align}
J_{11}(\omega) &= J_{\rm TM}(\omega;\,2.181802\times10^{-3},\,1.0,\,0.1) \nonumber\\
&+J_{\rm TM}(\omega;\,5.780959\times10^{-2},\,1.0,\,0.5) \nonumber\\
J_{22}(\omega) &= J_{\rm TM}(\omega;\,8.727208\times10^{-3},\,1.0,\,0.1)\nonumber\\
&+J_{\rm TM}(\omega;\,9.634932\times10^{-3},\,1.0,\,0.5).
\label{eq:J11J22App}
\end{align}
In the first example, the correlation coefficient is equal to one at each frequency $J_{12}(\omega)=\sqrt{(J_{11}(\omega)J_{22}(\omega)}$, so that the rank of the $\mathbf{J}(\omega)$ is one. In the second case, $r(\omega)<1$ and the cross term is given by:
\begin{equation}
J_{12}(\omega) = J_{\rm TM}(\omega;\,4.363604\times10^{-3},\,1.0,\,0.1).
\label{eq:J12App}
\end{equation}

\begin{figure}[t]
  \centering
  \includegraphics[width=\columnwidth]{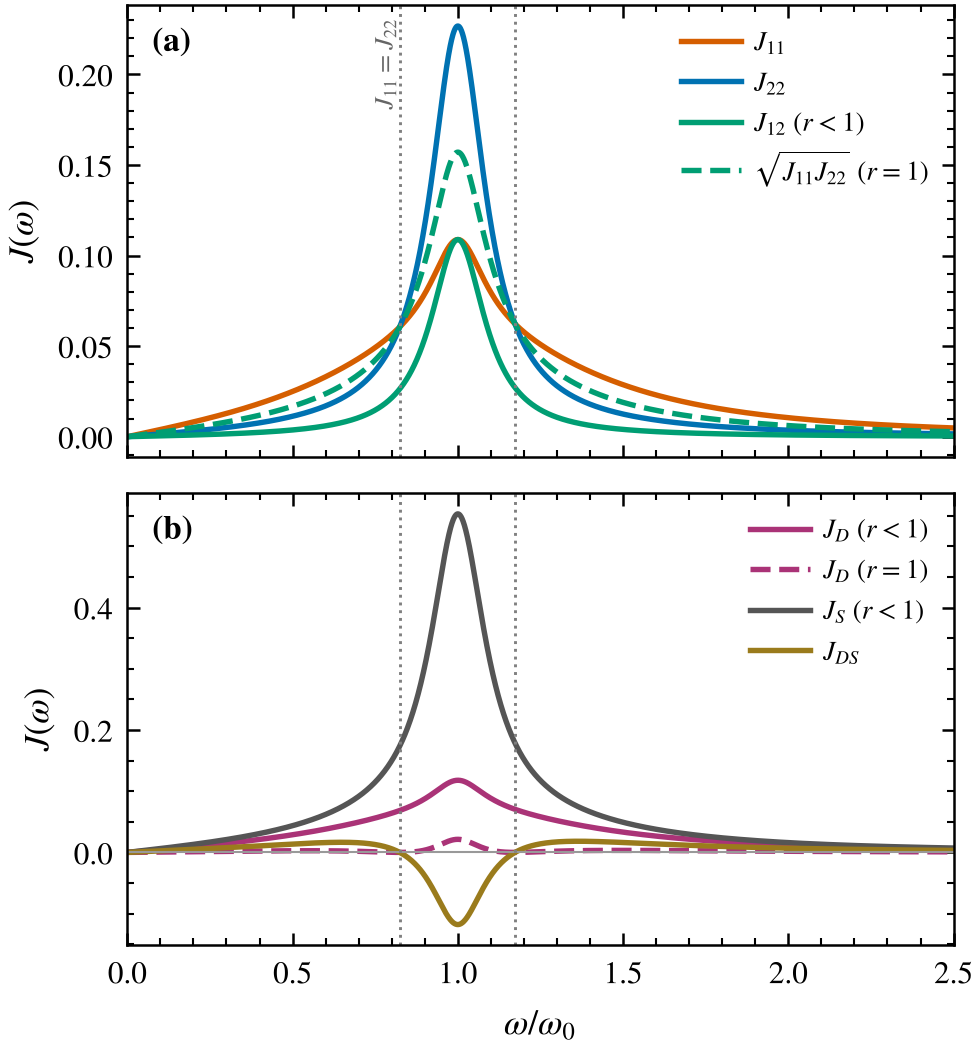}
  \caption{Spectral densities of Eqs.~(D1)--(D2). (a) $J_{11}$, $J_{22}$, $J_{12}$ ($r<1$) and
  $\sqrt{J_{11}J_{22}}$ ($r=1$). (b) $J_D$ for $r<1$ and $r=1$, $J_S$ and $J_{DS}$. Dotted lines:
  frequencies $\omega=0.82$ and $1.17$, where $J_{11}=J_{22}$ and $J_{DS}=0$.}
  \label{fig:densB2}
\end{figure}

These spectral densities are shown in Fig.~\ref{fig:densB2}. At $\omega=0.82$ and $1.17$,
$J_{11}=J_{22}$, so that $J_{DS}$ changes sign and, for $r=1$, $J_D$ vanishes.

\begin{figure*} 
\centering
\includegraphics[width=\textwidth]{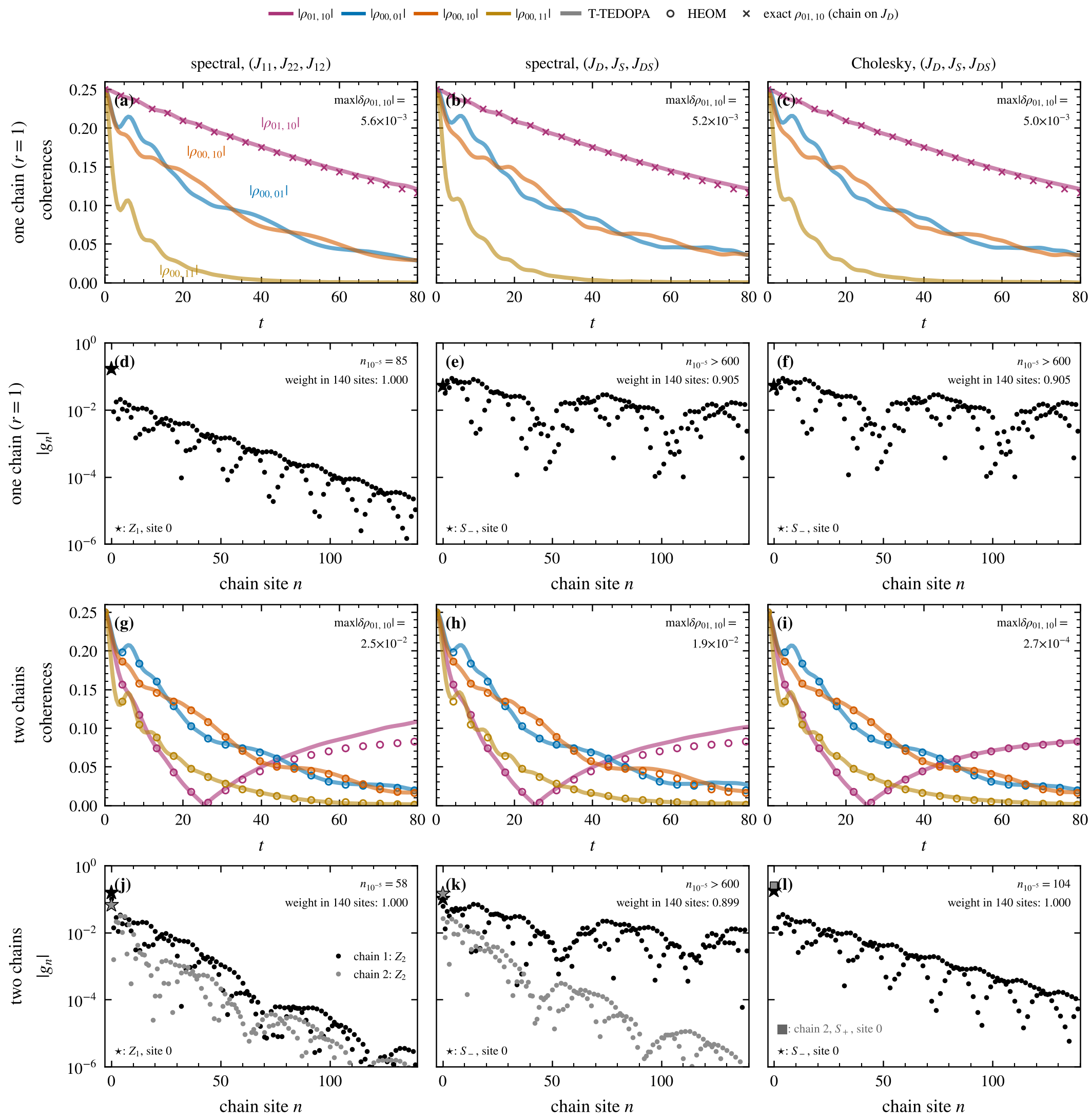}
\caption{Coherences for $V=0.1$ and chains obtained with three factorizations: $A_D$ (Eq.(\ref{eq:AD})) with $Z_1$ on the first site , $A_{ds}$ (Eq.(\ref{eq:Ads})) with $S_-$ on the first site and $A_C$ (Eq.(\ref{eq:AC})) for the densities of Eqs.~(\ref{eq:J11J22App}) and (\ref{eq:J12App}). (a)--(f) one chain ($r(\omega)=1$); (g)--(l) two chains ($r(\omega)<1$). (a)--(c), (g)--(i) Coherences
(T-TEDOPA, $N=140$, $d=3$, $b=16$, lines), compared with the exact $|\rho_{01,10}|$ given by a single chain
on $J_D^\beta$ (crosses) for $r=1$ and with HEOM (circles) for $r<1$; $\max|\delta\rho_{01,10}|$: largest
deviation of $|\rho_{01,10}|$ for $t\le80$. (d)--(f), (j)--(l) Corresponding chains: stars, operator
attached to the first site; dots, long-range couplings $|g_n|$ of the other operator to chain 1 (black)
and chain 2 (grey); square in (l), chain 2 coupled to $S_+$ through its first site only. For $r=1$ the
factorization of $\mathbf J^\beta_{ds}$ is unique, so that (e) and (f) are identical. $n_{10^{-5}}$:
number of sites after which the remaining long-range weight is below $10^{-5}$; the fraction of this
weight within 140 sites is also given. Initial state
$(|00\rangle+|01\rangle+|10\rangle+|11\rangle)/2$, $T=0.25$.}
\label{fig:chains}
\label{fig:app_TEDOPA}
\end{figure*}

Figure \ref{fig:app_TEDOPA} gives the evolution of the main coherences starting from the initial superposed state $|\psi(0)\rangle=(|00\rangle+|01\rangle+|10\rangle)+|11\rangle)/2$, at $T=0.25$, computed using the three factorizations: $A_D$ (Eq.(\ref{eq:AD})) (first column), $A_{ds}$ (Eq.(\ref{eq:Ads})) (second column) and the Cholesky factorization $A_C$ (Eq.(\ref{eq:AC})) (third column). The corresponding coefficients of the chains are provided below those of the coherences. All the examples are for the exchange coupling $V=0.1$.  In panels (a), (b) and (c) the coherence $|\rho_{01,10}(t)|$ in the single excited subspace is compared with the result computed with the single chain build on $J_D^\beta(\omega)$. The maximum error is indicated. In panels (g), (h) and (i) the comparison is made with the HEOM results in open circles. The maximum deviation is also indicated. 

\subparagraph{One-chain case.} When $r(\omega)=1$, the spectral density $\mathbf{J}^\beta(\omega)$ has the unique non-zero eigenvalue $\Lambda_{+}^{'}(\omega)$ (Eq.(\ref{eq:lambdaeff+})) and any factorization provides thus a single chain. Cholesky and the spectral factorization $A_{ds}$ lead to the same effective coupling operator and an identical chain. By choosing the coefficient of \(S_-\) equal to one, the system–bath interaction can be written as  
\begin{equation}
 \widetilde{S}_+(\omega)=S_-+\sqrt{J_S^\beta(\omega)/J_D^\beta(\omega)} S_+ . 
\end{equation}
 The coefficient of $S_+$ diverges when $J_{11}^\beta=J_{22}^\beta$ and this explains the slow convergence of the long-range coefficients. On the contrary, using the factorization $A_D$, the frequency dependent operator $Z^{'}_+$ (Eq.(\ref{eq:newS+-})) involves a smoothly varying ratio $J_{22}^\beta/J_{11}^\beta$ ensuring a faster convergence.

\subparagraph{Two-chain case.}
When using the spectral factorization of either $\mathbf{J}^\beta (\omega)$ or $\mathbf{J}_{ds}^\beta (\omega)$, simulation in the whole space with $r(\omega) \neq 1$ involves two chains linked to $Z_1$ or $S_-$ with long-range interactions since there are then two non-zero eigenvalues and frequency dependent eigenvectors. On the contrary, this example illustrates the efficiency of the Cholesky factorization since now only one chain exhibits long-range couplings for the transformed bath linked to both $S_-$ and $S_+$ while the second one is a standard chain because the bath interacts only with $S_+$. %The corresponding operational density is then $J_D^\beta$ as it is when one considers only the one-excited subspace.

%When $r(\omega) \neq 1$, the diagonalization of $\mathbf{J}^\beta(\omega)$ at each frequency, $\mathbf{J}^\beta(\omega)=\mathbf{U}(\omega)\mathbf{\Lambda}(\omega)\mathbf{U}^T(\omega)$ provides two effective densities $\Lambda_{\pm}^{'}(\omega)$ (Eq.(\ref{eq:lambdaeff+-})). The system-bath coupling is then written with the frequency-dependent operators $S_{\pm}(\omega)$ (Eq.(\ref{eq:newS+-})). Each non-vanishing effective density defines an independent chain $g_{i,n}^{(\pm)}$ (Eq.(\ref{eq:gn_TEDOPA})). For each chain, $Z_1$ couples only to the first site while $Z_2$ couples to all sites through the long-range couplings given in panels (e) for $V=0$ and (i) for $V=0.1$. The comparison of the evolution of $|\rho_{01,10}(t)|$ in the two cases with $r=1$ (c) and $r\neq 1$ (f), illustrates the strong effect of the weak correlation mainly at low frequencies since the $J_{12}$ density is peaked near $\Omega_0=1$ in the $ r\neq 1$ example. $J_{D}(\omega)$ becomes nearly equal to $J_{11}+J_{22}$ due to the vanishing crossed term at low frequencies. On the contrary, the other coherences that depend mainly on the local densities have the same evolution in both situations.  

%\subparagraph{Numerical conditions}

%The thermalized densities are sampled on the extended domain $\omega\in[-2.5,4]$,including negative frequencies [Refs.~37,38], with $\delta\omega=10^{-2}$. The chain coefficients $\omega_{\pm,n}$, $t_{\pm,n}$, $\sqrt{\kappa_\pm}$ and $g_{\pm,n}$ are obtained from the discretized measures $\bar\Lambda_\pm$ by  constructing the orthogonal polynomials $p^\pm_n$ by the three-term recurrence of Refs.~[39,73]. The chains are truncated at $L=200$ sites. The long-range expansion of $\eta_\pm$ is converged on this basis: the retained fraction of the $Z_2$ coupling weight, $\sum_n g_{\pm,n}^2\big/\!\int\Lambda^{\rm eff}_\pm\eta_\pm^2$, exceeds $1-10^{-5}$. \begin{itemize} \item For $V=0$, the coupling commutes with $H_S$ and the chains remain in multimode coherent states conditioned on the system state. The dynamics is then evaluated exactly, without truncation of the local Fock space; for this panel the chains are extended to $\omega\in[-10,10]$ with $L=900$. \item For $V=0.1$, the wave function of the system and the chains is propagated as a matrix product state with the two-site time-dependent variational principle. We use a local Fock dimension $d=3$, a maximal bond dimension $D=12$ (relative singular-value cutoff $10^{-9}$) and a time step $\delta t=0.5$. \end{itemize} Convergence was checked by comparison with $L=900$ on $[-10,10]$ at $V=0$ (deviation below $5\times10^{-5}$ up to $t=100$), and with $\delta t=0.25$, $D=16$ at $V=0.1$ (deviation $3\times10^{-5}$).

\subparagraph{Numerical conditions}
 
(a) \emph{Chain mapping.} The thermal spectral densities
$J^\beta_{ij}(\omega)$ are sampled on the extended domain
$\omega\in[-2.5,4]$, which includes the negative frequencies \cite{Tamascelli2019,Tamascelli2020}, with $\delta\omega=1 \times10^{-2}$. At each frequency, $\mathbf J^\beta(\omega)$ is diagonalized. %Each non-vanishing density
%$\Lambda_{eff\pm}(\omega)$ (Eq.(\ref{eq:lambdaeff+-})) %defines a chain. Its on-site energies and nearest-neighbour couplings are obtained, together with the polynomials $p_{\pm,n}(\omega)$, from the three-term recurrence relation
%\cite{Chin2010,deVega2015}; the system-to-chain coefficients $g^{(\pm)}_{i,n}$ are then given by Eq.(\ref{eq:gn_TEDOPA}) \cite{Lacroix2021}. $Z_1$ couples only to the first site, with the coefficient $\sqrt{\kappa_\pm}$, and $Z_2$ to all sites.
Each chain is truncated at $N=140$ sites; the fraction of the long-range coupling weight carried by these $N$ sites is given in Fig. \ref{fig:app_TEDOPA}. The length required for the neglected fraction of the coupling weight to $Z_2$, $\sum_{n<L}\big(g^{(\pm)}_{2,n}\big)^2/\sum_{n}\big(g^{(\pm)}_{2,n}\big)^2$, to be less than
 $1\times 10^{-5}$ is also indicated. %With these lengths, the excitation front emitted by the system, which travelsabout three sites per unit time, does not come back to the system within the simulated time.

(b) \emph{Propagation.} The wave function of the system and of the chains is written as an MPS, with the two-qubit system as a single site of dimension 4 placed between the two chains. The Hamiltonian, including the long-range couplings, is encoded exactly as a matrix
product operator of bond dimension 6, and the state is propagated with the two-site time-dependent variational principle. We use a Fock dimension $d=3$, a time step $\delta t=0.5$, a relative singular-value cutoff of $10^{-9}$ and a maximal bond dimension $b=16$ for the full
correlated baths ($b=12$ for the approximations with independent baths in Fig.~\ref{fig:spinlock} and for the single-chain simulations of Fig.~\ref{fig:ModelB_1bath}). The chains do not depend on the system Hamiltonian and are the same for all
values of $V$; the spin-locking simulations (Fig.~\ref{fig:spinlock}) use the same parameters with $H_S$ of Eq.~(\ref{eq:spinlock}).

%\emph{c. Accuracy.} At $V=0$, the T-TEDOPA coherences of Fig.~\ref{fig:app_TEDOPA} agree with the cumulant solution within $2.6\times10^{-3}$ for two chains and $7.8\times10^{-3}$ for one chain up to $t=80$; the largest deviation of the one-chain case is on $\rho_{01,10}$. In the single-excitation block, the system couples through $S_-=(Z_1-Z_2)/2$, which contains the long-range coupling of $Z_2$; the bath excitations are then created along the whole chain, which requires a larger bond dimension than a nearest-neighbour chain. A chain built directly on $J_D^\beta$, as in Fig.~6, reproduces this coherence within $7\times10^{-4}$. For $V=0.1$, increasing the bond dimension from $b=16$ to $b=24$ changes the coherences by less than $1.2\times10^{-3}$ (one chain) and $6.3\times10^{-3}$ (two chains). The simulations of Figs.~6, 7 and 9 were checked in the same way.

(c) \emph{Comparison with HEOM.} For the two-chain model in Fig.~\ref{fig:app_TEDOPA}, the $J_{lm}^\beta(\omega)$ densities are modeled by TM functions (Eqs.(\ref{eq:TM}),(\ref{eq:J11J22App}) and (\ref{eq:J12App})) for the spectral densities and a Matsubara expansion for the Bose function. Each TM function involves two decay modes and at $T=0.25$, 5 Matsubara terms are considered. In this simulation, with a hierarchy level $L=4$ and a total decay modes $K=\sum\nolimits_{l,m=1}^{2}{{{K}_{lm}}}=32$, the number of auxiliary matrices is $N_{\rm ADO}= 58905$ and $N_{\rm HEOM}=16N_{\rm ADO}=942480$ stored numbers. With two chains of $N=140$ sites, $d=3$ and $b=16$, T-TEDOPA stores $2Ndb^2\simeq2.2\times10^5$ numbers. At this weak coupling and high temperature, HEOM converges at a low hierarchy level and is less demanding. The advantage of the chain mapping appears at stronger coupling and lower temperature \cite{LeDe2024}.

All the T-TEDOPA simulations may be done with the MPSDynamics Julia package \cite{mpsdynamics_zenodo}.
The HEOM simulations with de-correlated multi baths may be done by using different software such as QuTip (QuTip-BOFiN HEOMSOLVER) \cite{QuTiP-BoFiN2023} or HEOM-MB (HEOM for multi baths) \cite{Tanimura2024} or mpsqd (A matrix product state based Python package to simulate closed and open system quantum dynamics) \cite{Guan-Shi2024}. The correlated simulations are done in our applications with an in-house HEOM code \cite{Jaouadi2022,Mangaud2023,LeDe2024} extended to treat the correlated case \cite{LeDe2026}.

%T-TEDOPA with the factorization of Eq.~(\ref{eq:gn_TEDOPA}) ($Z_1$ on the first site) reproduces $\rho_{00,01}$, $\rho_{00,10}$ and $\rho_{00,11}$ within $2.5\times10^{-3}$, but $\rho_{01,10}$ deviates by up to $2.5\times10^{-2}$ for $t>40$, and this deviation decreases only slowly with the bond dimension ($1.5\times10^{-2}$ for $b=32$) and not with the chain length ($N=200$), for the reason given above. %The factorization of $\mathbf J^\beta(\omega)$ is not unique. Instead of diagonalizing it, one can write $H_{SB}=S_-B_D+S_+B_S$ [Eq.~(8)] with the fixed operators $S_\pm$ of Eq.~(9), and factorize the matrix of $B_D$, $B_S$, with elements $J_D^\beta$, $J_S^\beta$ and $J_{DS}^\beta$, by a Cholesky decomposition: $S_-$ couples only to the first site of a chain built on $J_D^\beta$, $S_+$ has long-range couplings to this chain, $\propto J_{DS}^\beta$, and a nearest-neighbour coupling to a second chain built on $J_S^\beta-(J_{DS}^\beta)^2/J_D^\beta$. In the single-excitation block $S_+$ vanishes, and $\rho_{01,10}$ is given by a single standard chain on $J_D^\beta$. With the same $N=140$, $d=3$ and $b=16$, all the coherences agree with HEOM; this factorization is used in Fig.~10(h) and (i). This choice is not favourable for $r=1$, where the long-range coupling of $S_+$ extends beyond $N=140$ sites: 
%The most efficient representation depends on the spectral matrix. 

\bibliography{bib_correl_2}

@article{Aolita2015,
doi = {10.1088/0034-4885/78/4/042001},
url = {https://doi.org/10.1088/0034-4885/78/4/042001},
year = {2015},
month = {mar},
publisher = {IOP Publishing},
volume = {78},
number = {4},
pages = {042001},
author = {Aolita, Leandro and de Melo, Fernando and Davidovich, Luiz},
title = {Open-system dynamics of entanglement:a key issues review},
journal = {Reports on Progress in Physics},

}

@article{Streltsov2017,
  title = {Colloquium: Quantum coherence as a resource},
  author = {Streltsov, Alexander and Adesso, Gerardo and Plenio, Martin B.},
  journal = {Rev. Mod. Phys.},
  volume = {89},
  issue = {4},
  pages = {041003},
  numpages = {34},
  year = {2017},
  month = {Oct},
  publisher = {American Physical Society},
  doi = {10.1103/RevModPhys.89.041003},
  url = {https://link.aps.org/doi/10.1103/RevModPhys.89.041003}
}

@article{Bennett2000,
  title = {Quantum information and computation},
  author = {Bennett, Charles H. and DiVincenzo, David P.},
  journal = {Nature},
  volume = {404},
  issue = {6775},
  pages = {247},
  numpages = {8},
  year = {2000},
  doi = {10.1038/35005001},
  url = {https://doi.org/10.1038/35005001}
}

@article{Devitt2013,
doi = {10.1088/0034-4885/76/7/076001},
url = {https://doi.org/10.1088/0034-4885/76/7/076001},
year = {2013},
month = {jun},
publisher = {IOP Publishing},
volume = {76},
number = {7},
pages = {076001},
author = {Devitt, Simon J and Munro, William J and Nemoto, Kae},
title = {Quantum error correction for beginners},
journal = {Reports on Progress in Physics}
}

@article{LeDe2026,
    author = {Le Dé, Brieuc and Mangaud, Etienne and Chin, Alex W. and Desouter-Lecomte, Michèle},
    title = {Revisiting crossed-correlated baths in open quantum systems simulated by {HEOM} or {T-TEDOPA}},
    journal = {J. Chem. Phys.},
    volume = {165},
    number = {1},
    pages = {014101},
    year = {2026},
    month = {07},
    issn = {0021-9606},
    doi = {10.1063/5.0340260},
    url = {https://doi.org/10.1063/5.0340260},

}

@article{Lidar1998,
  title = {Decoherence-Free Subspaces for Quantum Computation},
  author = {Lidar, D. A. and Chuang, I. L. and Whaley, K. B.},
  journal = {Phys. Rev. Lett.},
  volume = {81},
  issue = {12},
  pages = {2594--2597},
  numpages = {0},
  year = {1998},
  month = {Sep},
  publisher = {American Physical Society},
  doi = {10.1103/PhysRevLett.81.2594},
  url = {https://link.aps.org/doi/10.1103/PhysRevLett.81.2594}
}

@article{Liu2026,
  title = {Efficient preparation of decoherence-free subspace basis states},
  author = {Li, Zi-Ming and Liu, Yu-xi},
  journal = {Phys. Rev. A},
  volume = {113},
  issue = {1},
  pages = {012410},
  numpages = {19},
  year = {2026},
  month = {Jan},
  publisher = {American Physical Society},
  doi = {10.1103/ndjm-z894},
  url = {https://link.aps.org/doi/10.1103/ndjm-z894}
}

@article{Makarov1994,
title = {Path integrals for dissipative systems by tensor multiplication. Condensed phase quantum dynamics for arbitrarily long time},
journal = {Chemical Physics Letters},
volume = {221},
number = {5},
pages = {482-491},
year = {1994},
issn = {0009-2614},
doi = {https://doi.org/10.1016/0009-2614(94)00275-4},
url = {https://www.sciencedirect.com/science/article/pii/0009261494002754},
author = {Dmitrii E. Makarov and Nancy Makri}
}

@article{Makri1995,
    author = {Makri, Nancy and Makarov, Dmitrii E.},
    title = {Tensor propagator for iterative quantum time evolution of reduced density matrices. I. Theory},
    journal = {J. Chem. Phys.},
    volume = {102},
    number = {11},
    pages = {4600-4610},
    year = {1995},
    month = {03},
    issn = {0021-9606},
    doi = {10.1063/1.469508},
    url = {https://doi.org/10.1063/1.469508},

}

@article{Link2024,
  title = {Open Quantum System Dynamics from Infinite Tensor Network Contraction},
  author = {Link, Valentin and Tu, Hong-Hao and Strunz, Walter T.},
  journal = {Phys. Rev. Lett.},
  volume = {132},
  issue = {20},
  pages = {200403},
  numpages = {7},
  year = {2024},
  month = {May},
  publisher = {American Physical Society},
  doi = {10.1103/PhysRevLett.132.200403},
  url = {https://link.aps.org/doi/10.1103/PhysRevLett.132.200403}
}

@article{ZhangShi2025,
  title = {Time-evolving matrix product operator method in a nondiagonal basis set based on the derivative of the path-integral expression},
  author = {Zhang, Shuocang and Shi, Qiang},
  journal = {Phys. Rev. A},
  volume = {111},
  issue = {6},
  pages = {062210},
  numpages = {8},
  year = {2025},
  month = {Jun},
  publisher = {American Physical Society},
  doi = {10.1103/2tdf-q8fp},
  url = {https://link.aps.org/doi/10.1103/2tdf-q8fp}
}

@article{Lovett2023,
  title = {Tensor network simulation of chains of non-Markovian open quantum systems},
  author = {Fux, Gerald E. and Kilda, Dainius and Lovett, Brendon W. and Keeling, Jonathan},
  journal = {Phys. Rev. Res.},
  volume = {5},
  issue = {3},
  pages = {033078},
  numpages = {14},
  year = {2023},
  month = {Aug},
  publisher = {American Physical Society},
  doi = {10.1103/PhysRevResearch.5.033078},
  url = {https://link.aps.org/doi/10.1103/PhysRevResearch.5.033078}
}

@article{Pruschke2008,
  title = {Numerical renormalization group method for quantum impurity systems},
  author = {Bulla, Ralf and Costi, Theo A. and Pruschke, Thomas},
  journal = {Rev. Mod. Phys.},
  volume = {80},
  issue = {2},
  pages = {395--450},
  numpages = {0},
  year = {2008},
  month = {Apr},
  publisher = {American Physical Society},
  doi = {10.1103/RevModPhys.80.395},
  url = {https://link.aps.org/doi/10.1103/RevModPhys.80.395}
}

@article{ShiChen2026,
  title = {Simulation of one and two qubit superconducting quantum gates in the presence of non-Markovian $1/f$ noise},
  author = {Chen, Yinjia and Zhang, Shuocang and Shi, Qiang},
  journal = {Phys. Rev. B},
  volume = {113},
  issue = {9},
  pages = {094302},
  numpages = {13},
  year = {2026},
  month = {Mar},
  publisher = {American Physical Society},
  doi = {10.1103/yvx1-nmg5},
  url = {https://link.aps.org/doi/10.1103/yvx1-nmg5}
}

@article{Glebov2009,
  title = {A new form of the redfield equation for dissipative systems related to the matrix of correlation functions},
  author = {Glebov, I. O. and Eremin, V. V.},
  journal = {Theoretical and Mathematical Physics},
  volume = {161},
  issue = {1},
  pages = {1393},
  numpages = {9},
  year = {2009},
  publisher = {Springer},
  doi = {10.1007/s11232-009-0125-0},
  url = {https://doi.org/10.1007/s11232-009-0125-0}
}

@article{Ankerhold2026,
  title = {Colloquium: Simulating non-Markovian dynamics in open quantum systems},
  author = {Xu, Meng and Vadimov, Vasilii and Stockburger, J. T. and Ankerhold, J.},
  journal = {Rev. Mod. Phys.},
  volume = {98},
  issue = {2},
  pages = {021002},
  numpages = {26},
  year = {2026},
  month = {May},
  publisher = {American Physical Society},
  doi = {10.1103/w3nw-hbjc},
  url = {https://link.aps.org/doi/10.1103/w3nw-hbjc}
}

@article{Chin2013,
  title = {The role of non-equilibrium vibrational structures in electronic coherence and recoherence in pigment–protein complexes},
  author = {Chin, A. W. and Prior, J. and Rosenbach, R. and Caycedo-Soler, F. and Huelga, S. F. and Plenio, M. B.},
  journal = {Nature Physics},
  volume = {9},
  issue = {2},
  pages = {113},
  numpages = {5},
  year = {2013},
  doi = {10.1038/nphys2515},
  url = {https://doi.org/10.1038/nphys2515}
}

@article{NazirMcCutcheon2016,
doi = {10.1088/0953-8984/28/10/103002},
url = {https://doi.org/10.1088/0953-8984/28/10/103002},
year = {2016},
month = {feb},
publisher = {IOP Publishing},
volume = {28},
number = {10},
pages = {103002},
author = {Nazir, Ahsan and McCutcheon, Dara P S},
title = {Modelling exciton–phonon interactions in optically driven quantum dots},
journal = {Journal of Physics: Condensed Matter}
}

@article{Jelezko2006,
author = {Jelezko, F. and Wrachtrup, J.},
title = {Single defect centres in diamond: A review},
journal = {physica status solidi (a)},
volume = {203},
number = {13},
pages = {3207-3225},
doi = {https://doi.org/10.1002/pssa.200671403},
url = {https://onlinelibrary.wiley.com/doi/abs/10.1002/pssa.200671403},
year = {2006}
}

@book{Breuer2002,
	Author = {Breuer, H.-P. and Petruccione, F.},
	Publisher = {Oxford University Press},
	Title = {The Theory of Open Quantum Systems},
	Year = {2002}}

@article{QuTiP-BoFiN2023,
  title = {QuTiP-BoFiN: A bosonic and fermionic numerical hierarchical-equations-of-motion library with applications in light-harvesting, quantum control, and single-molecule electronics},
  author = {Lambert, Neill and Raheja, Tarun and Cross, Simon and Menczel, Paul and Ahmed, Shahnawaz and Pitchford, Alexander and Burgarth, Daniel and Nori, Franco},
  journal = {Phys. Rev. Res.},
  volume = {5},
  issue = {1},
  pages = {013181},
  numpages = {18},
  year = {2023},
  month = {Mar},
  publisher = {American Physical Society},
  doi = {10.1103/PhysRevResearch.5.013181},
  url = {https://link.aps.org/doi/10.1103/PhysRevResearch.5.013181}
}

@article{Guan-Shi2024,
    author = {Guan, Weizhong and Bao, Peng and Peng, Jiawei and Lan, Zhenggang and Shi, Qiang},
    title = {mpsqd: A matrix product state based Python package to simulate closed and open system quantum dynamics},
    journal = {J. Chem. Phys.},
    volume = {161},
    number = {12},
    pages = {122501},
    year = {2024},
    month = {09},
    issn = {0021-9606},
    doi = {10.1063/5.0226214},
    url = {https://doi.org/10.1063/5.0226214},
}

@misc{Lacroix2026,
      title={Tensor network methods for non-perturbative dynamics of open quantum systems}, 
      author={Thibaut Lacroix and Adam Burgess and Nicola Lorenzoni and Julian Wiercinski and Kian Damezin and James Lim and Dario Tamascelli and Alex W. Chin and Moritz Cygorek and Brendon W. Lovett and Jonathan Keeling and Susana F. Huelga and Martin B. Plenio and Erik M. Gauger},
      year={2026},
      eprint={2608.09850},
      archivePrefix={arXiv},
      primaryClass={quant-ph},
      url={https://arxiv.org/abs/2608.09850}, 
}

@article{Fleming2010,
  title = {Quantum Coherence and Its Interplay with Protein Environments in Photosynthetic Electronic Energy Transfer},
  volume = {12},
  issn = {1463-9084},
  number = {27},
  journal = {Phys. Chem. Chem. Phys.},
  doi = {10.1039/C003389H},
  author = {Ishizaki, Akihito and Calhoun, Tessa R. and {Schlau-Cohen}, Gabriela S. and Fleming, Graham R.},
  month = jul,
  year = {2010},
  pages = {7319-7337}
}

@book{Domcke2011,
  title = {Conical Intersection: Theory, Computation and Experiment},
  publisher = {{N.J. Hackensack, World Scientific}},
  author = { Domcke, Wolfgang and  Yarkony, David and  Koppel, Horst},
  year = {2011}
}

@article{Burghardt2025,
    author = {Błasiak, Bartosz and Brey, Dominik and Martinazzo, Rocco and Burghardt, Irene},
    title = {Quantum dynamics at conical intersections in solution. II. Multiconfigurational wavefunction dynamics at finite temperature},
    journal = {J. Chem. Phys.},
    volume = {163},
    number = {12},
    pages = {124109},
    year = {2025},
    month = {09},
    issn = {0021-9606},
    doi = {10.1063/5.0284504},
    url = {https://doi.org/10.1063/5.0284504},

}

@article{Makri2023,
    author = {Makri, Nancy},
    title = {Topological aspects of system-bath Hamiltonians and a vector model for multisite systems coupled to local, correlated, or common baths},
    journal = {The Journal of Chemical Physics},
    volume = {158},
    number = {14},
    pages = {144107},
    year = {2023},
    month = {04},
    issn = {0021-9606},
    doi = {10.1063/5.0147135},
    url = {https://doi.org/10.1063/5.0147135},

}

@article{Ishizaki2010,
doi = {10.1088/1367-2630/12/5/055004},
url = {https://doi.org/10.1088/1367-2630/12/5/055004},
year = {2010},
month = {may},
publisher = {},
volume = {12},
number = {5},
pages = {055004},
author = {Ishizaki, Akihito and Fleming, Graham R},
title = {Quantum superpositions in photosynthetic light harvesting: delocalization and entanglement},
journal = {New Journal of Physics}
}

@article{Silbey2010,
    author = {Chen, Xin and Silbey, Robert J.},
    title = {Effect of correlation of local fluctuations on exciton coherence},
    journal = {J. Chem. Phys.},
    volume = {132},
    number = {20},
    pages = {204503},
    year = {2010},
    month = {05},
    issn = {0021-9606},
    doi = {10.1063/1.3435211},
    url = {https://doi.org/10.1063/1.3435211},

}

@article{Silbey2012,
    author = {Vlaming, Sebastiaan M. and Silbey, Robert J.},
    title = {Correlated intermolecular coupling fluctuations in photosynthetic complexes},
    journal = {J. Chem. Phys.},
    volume = {136},
    number = {5},
    pages = {055102},
    year = {2012},
    month = {02},
    issn = {0021-9606},
    doi = {10.1063/1.3682988},
    url = {https://doi.org/10.1063/1.3682988},

}

@article{Schulten2011,
    author = {Strümpfer, Johan and Schulten, Klaus},
    title = {The effect of correlated bath fluctuations on exciton transfer},
    journal = {J. Chem. Phys.},
    volume = {134},
    number = {9},
    pages = {095102},
    year = {2011},
    month = {03},
    issn = {0021-9606},
    doi = {10.1063/1.3557042},
    url = {https://doi.org/10.1063/1.3557042},

}

@article{Plenio2017,
    author = {Lim, James and Ing, David J. and Rosskopf, Joachim and Jeske, Jan and Cole, Jared H. and Huelga, Susana F. and Plenio, Martin B.},
    title = {Signatures of spatially correlated noise and non-secular effects in two-dimensional electronic spectroscopy},
    journal = {The Journal of Chemical Physics},
    volume = {146},
    number = {2},
    pages = {024109},
    year = {2017},
    month = {01},
    issn = {0021-9606},
    doi = {10.1063/1.4973975},
    url = {https://doi.org/10.1063/1.4973975},

}

@article{Jaouadi2022,
  title = {Laser-controlled electronic symmetry breaking in a phenylene ethynylene dimer: Simulation by the hierarchical equations of motion and optimal control},
  author = {Jaouadi, Amine and Galiana, Joachim and Mangaud, Etienne and Lasorne, Benjamin and Atabek, Osman and Desouter-Lecomte, Mich\`ele},
  journal = {Phys. Rev. A},
  volume = {106},
  issue = {4},
  pages = {043121},
  numpages = {15},
  year = {2022},
  month = {Oct},
  publisher = {American Physical Society},
  doi = {10.1103/PhysRevA.106.043121}
}

@article{Zuehlsdorff2024,
    author = {Lambertson, Evan and Bashirova, Dayana and Hunter, Kye E. and Hansen, Benhardt and Zuehlsdorff, Tim J.},
    title = {Computing linear optical spectra in the presence of nonadiabatic effects on graphics processing units using molecular dynamics and tensor-network approaches},
    journal = {J. Chem. Phys.},
    volume = {161},
    number = {11},
    pages = {114101},
    year = {2024},
    month = {09},
    issn = {0021-9606},
    doi = {10.1063/5.0224316},
    url = {https://doi.org/10.1063/5.0224316},

}

@article{DunnettMB2021,
    author = {Dunnett, Angus J. and Gowland, Duncan and Isborn, Christine M. and Chin, Alex W. and Zuehlsdorff, Tim J.},
    title = "{Influence of non-adiabatic effects on linear absorption spectra in the condensed phase: Methylene blue}",
    journal = {J. Chem. Phys.},
    volume = {155},
    number = {14},
    pages = {144112},
    year = {2021},
    month = {10},
    doi = {10.1063/5.0062950},
    url = {https://doi.org/10.1063/5.0062950},

}

@article{Yan2002,
    author = {Xu, Ruixue and Yan, YiJing},
    title = { Theory of open quantum systems},
    journal = {J. Chem. Phys.},
    volume = {116},
    number = {21},
    pages = {9196-9206},
    year = {2002},
    month = {06},
    issn = {0021-9606},
    doi = {10.1063/1.1474579},
    url = {https://doi.org/10.1063/1.1474579},

}

@article{Yan2005,
   author = "Yan, YiJing and Xu, RuiXue",
   title = "QUANTUM MECHANICS OF DISSIPATIVE SYSTEMS", 
   journal= "Annual Review of Physical Chemistry",
   year = "2005",
   volume = "56",
   number = "Volume 56, 2005",
   pages = "187-219",
   doi = "https://doi.org/10.1146/annurev.physchem.55.091602.094425",
   url = "https://www.annualreviews.org/content/journals/10.1146/annurev.physchem.55.091602.094425",
   publisher = "Annual Reviews",
   issn = "1545-1593",
   type = "Journal Article",
  }

@article{LeDe2024,
    author = {Le Dé, Brieuc and Jaouadi, Amine and Mangaud, Etienne and Chin, Alex W. and Desouter-Lecomte, Michèle},
    title = {Managing temperature in open quantum systems strongly coupled with structured environments},
    journal = {J. Chem. Phys.},
    volume = {160},
    number = {24},
    pages = {244102},
    year = {2024},
    month = {06},
    issn = {0021-9606},
    doi = {10.1063/5.0214051},
    url = {https://doi.org/10.1063/5.0214051},

}

@article{Tamascelli2019,
  title = {Efficient Simulation of Finite-Temperature Open Quantum Systems},
  author = {Tamascelli, D. and Smirne, A. and Lim, J. and Huelga, S. F. and Plenio, M. B.},
  journal = {Phys. Rev. Lett.},
  volume = {123},
  issue = {9},
  pages = {090402},
  numpages = {6},
  year = {2019},
  month = {Aug},
  publisher = {American Physical Society},
  doi = {10.1103/PhysRevLett.123.090402},
  url = {https://link.aps.org/doi/10.1103/PhysRevLett.123.090402}
}

@article{Dunnett2021,
  
AUTHOR={Dunnett, Angus J. and Chin, Alex W.},   
	 
TITLE={Simulating Quantum Vibronic Dynamics at Finite Temperatures With Many Body Wave Functions at 0 K},      
	
JOURNAL={Frontiers in Chemistry},      
	
VOLUME={8},           
	
YEAR={2021},      
	  
URL={https://www.frontiersin.org/articles/10.3389/fchem.2020.600731},       
	
DOI={10.3389/fchem.2020.600731},      
	
ISSN={2296-2646},   
   

}

@article{Kubo1989,
  title = {Time {{Evolution}} of a {{Quantum System}} in {{Contact}} with a {{Nearly Gaussian-Markoffian Noise Bath}}},
  volume = {58},
  issn = {0031-9015},
  number = {1},
  journal = {J. Phys. Soc. Jpn.},
  doi = {10.1143/JPSJ.58.101},
  author = {Tanimura, Yoshitaka and Kubo, Ryogo},
  month = jan,
  year = {1989},
  pages = {101-114}
}

@article{Tanimura2006,
author = {Tanimura ,Yoshitaka},
title = {Stochastic Liouville, Langevin, Fokker–Planck, and Master Equation Approaches to Quantum Dissipative Systems},
journal = {Journal of the Physical Society of Japan},
volume = {75},
number = {8},
pages = {082001},
year = {2006},
doi = {10.1143/JPSJ.75.082001},
    
}

@article{Tanimura2020,
author = {Tanimura,Yoshitaka },
title = {Numerically “exact” approach to open quantum dynamics: The hierarchical equations of motion (HEOM)},
journal = {J. Chem. Phys.},
volume = {153},
number = {2},
pages = {020901},
year = {2020},
doi = {10.1063/5.0011599},

}

@article{Shi2024,
author = {Bai, Shuming and Zhang, Shuocang and Huang, Chenghong and Shi, Qiang},
title = {Hierarchical Equations of Motion for Quantum Chemical Dynamics: Recent Methodology Developments and Applications},
journal = {Accounts of Chemical Research},
volume = {57},
number = {21},
pages = {3151-3160},
year = {2024},
doi = {10.1021/acs.accounts.4c00492},
    note ={PMID: 39381954},

URL = { 
    
        https://doi.org/10.1021/acs.accounts.4c00492
    
    

},
eprint = { 
    
        https://doi.org/10.1021/acs.accounts.4c00492
    
    

}

}

@article{Yan2007,
  title = {Dynamics of quantum dissipation systems interacting with bosonic canonical bath: Hierarchical equations of motion approach},
  author = {Xu, Rui-Xue and Yan, YiJing},
  journal = {Phys. Rev. E},
  volume = {75},
  issue = {3},
  pages = {031107},
  numpages = {11},
  year = {2007},
  month = {Mar},
  publisher = {American Physical Society},
 
}

@article{Yan2009,
  title = {Efficient Hierarchical {{Liouville}} Space Propagator to Quantum Dissipative Dynamics},
  volume = {130},
  number = {8},
  journal = {J. Chem. Phys.},
  doi = {10.1063/1.3077918},
  author = {Shi, Qiang and Chen, Liping and Nan, Guangjun and Xu, Rui-Xue and Yan, YiJing},
  year = {2009},
  pages = {084105},
  
}

@article{Ishizaki_2005,
  title = {Quantum {{Dynamics}} of {{System Strongly Coupled}} to {{Low-Temperature Colored Noise Bath}}: {{Reduced Hierarchy Equations Approach}}},
  volume = {74},
  issn = {0031-9015},
  shorttitle = {Quantum {{Dynamics}} of {{System Strongly Coupled}} to {{Low-Temperature Colored Noise Bath}}},
  number = {12},
  journal = {J. Phys. Soc. Jpn.},
  doi = {10.1143/JPSJ.74.3131},
  author = {Ishizaki, Akihito and Tanimura, Yoshitaka},
  month = dec,
  year = {2005},
  pages = {3131-3134}
}

@article{Meier1999,
  title = {Non-{{Markovian}} Evolution of the Density Operator in the Presence of Strong Laser Fields},
  volume = {111},
  number = {8},
  journal = {J. Chem. Phys.},
  doi = {10.1063/1.479669},
  author = {Meier, Christoph and Tannor, David J.},
  year = {1999},
  pages = {3365-3376}
 
}

@article{Ishizaki_Fleming2009,
  title = {Unified Treatment of Quantum Coherent and Incoherent Hopping Dynamics in Electronic Energy Transfer: {{Reduced}} Hierarchy Equation Approach},
  volume = {130},
  issn = {00219606},
  shorttitle = {Unified Treatment of Quantum Coherent and Incoherent Hopping Dynamics in Electronic Energy Transfer},
  number = {23},
  journal = {J. Chem. Phys.},
  doi = {10.1063/1.3155372},
  author = {Ishizaki, Akihito and Fleming, Graham R.},
  year = {2009},
  pages = {234111}
}

@article{Shi2018,
author = {Shi,Qiang  and Xu,Yang  and Yan,Yaming  and Xu,Meng },
title = {Efficient propagation of the hierarchical equations of motion using the matrix product state method},
journal = {J. Chem. Phys.},
volume = {148},
number = {17},
pages = {174102},
year = {2018},
doi = {10.1063/1.5026753}

}

@article{Shi2020,
author = {Yan,Yaming  and Xing,Tao  and Shi,Qiang },
title = {A new method to improve the numerical stability of the hierarchical equations of motion for discrete harmonic oscillator modes},
journal = {J. Chem. Phys.},
volume = {153},
number = {20},
pages = {204109},
year = {2020},
doi = {10.1063/5.0027962}
   
}

@article{Burghardt2019,
    author = {Popp, Wjatscheslaw and Polkehn, Matthias and Hughes, Keith H. and Martinazzo, Rocco and Burghardt, Irene},
    title = {Vibronic coupling models for donor-acceptor aggregates using an effective-mode scheme: Application to mixed Frenkel and charge-transfer excitons in oligothiophene aggregates},
    journal = {The Journal of Chemical Physics},
    volume = {150},
    number = {24},
    pages = {244114},
    year = {2019},
    month = {06},
    issn = {0021-9606},
    doi = {10.1063/1.5100529},
    url = {https://doi.org/10.1063/1.5100529},

}

@article{Tokieda2025,
  title = {Testing bath correlation functions for open quantum dynamics simulations},
  author = {Tokieda, Masaaki},
  journal = {Phys. Rev. Res.},
  volume = {7},
  issue = {4},
  pages = {043178},
  numpages = {19},
  year = {2025},
  month = {Nov},
  publisher = {American Physical Society},
  doi = {10.1103/bv19-dtb1},
  url = {https://link.aps.org/doi/10.1103/bv19-dtb1}
}

@article{Mangaud2023,
author = {Mangaud, Etienne and Jaouadi, Amine and Chin, Alex and Desouter-Lecomte, Michèle},
title = {Survey of the hierarchical equations of motion in tensor-train format for non-Markovian quantum dynamics},
journal = {The European Physical Journal Special Topics},
volume = {232},
number = {12},
pages = {1847-1869},
year = {2023},
doi = {10.1140/epjs/s11734-023-00919-0},
   
}

@article{Xu2022,
  title = {Taming Quantum Noise for Efficient Low Temperature Simulations of Open Quantum Systems},
  author = {Xu, Meng and Yan, Yaming and Shi, Qiang and Ankerhold, J. and Stockburger, J. T.},
  journal = {Phys. Rev. Lett.},
  volume = {129},
  issue = {23},
  pages = {230601},
  numpages = {7},
  year = {2022},
  month = {Nov},
  publisher = {American Physical Society},
  doi = {10.1103/PhysRevLett.129.230601},
  url = {https://link.aps.org/doi/10.1103/PhysRevLett.129.230601}
}

@article{Yan2022,
    author = {Chen, Zi-Hao and Wang, Yao and Zheng, Xiao and Xu, Rui-Xue and Yan, YiJing},
    title = "{Universal time-domain Prony fitting decomposition for optimized hierarchical quantum master equations}",
    journal = {The Journal of Chemical Physics},
    volume = {156},
    number = {22},
    pages = {221102},
    year = {2022},
    month = {06},
    issn = {0021-9606},
    doi = {10.1063/5.0095961},
    url = {https://doi.org/10.1063/5.0095961},

}

@article{Lacroix2024,
    author = {Lacroix, Thibaut and Le Dé, Brieuc and Riva, Angela and Dunnett, Angus J. and Chin, Alex W.},
    title = {MPSDynamics.jl: Tensor network simulations for finite-temperature (non-Markovian) open quantum system dynamics},
    journal = {J. Chem. Phys.},
    volume = {161},
    number = {8},
    pages = {084116},
    year = {2024},
    month = {08},
    issn = {0021-9606},
    doi = {10.1063/5.0223107},
    url = {https://doi.org/10.1063/5.0223107},

}

@misc{mpsdynamics_zenodo,
	title = {shareloqs/{MPSDynamics}: v1.1},
	shorttitle = {{MPSDynamics}.jl: v1.1},
	url = {https://doi.org/10.5281/zenodo.11400776},
	publisher = {Zenodo},
	author = {Dunnett, Angus J. and Lacroix, Thibaut and Riva, Angela and Le Dé, Brieuc},
	month = may,
	year = {2024},
	doi = {10.5281/zenodo.11400776},
}

@article{Chin2010,
    author = {Chin, Alex W. and Rivas, Angel and Huelga, Susana F. and Plenio, Martin B.},
    title = {Exact mapping between system-reservoir quantum models and semi-infinite discrete chains using orthogonal polynomials},
    journal = {Journal of Mathematical Physics},
    volume = {51},
    number = {9},
    pages = {092109},
    year = {2010},
    month = {09},
    issn = {0022-2488},
    doi = {10.1063/1.3490188},
    url = {https://doi.org/10.1063/1.3490188},
  
}

@Article{Tamascelli2020,
AUTHOR = {Tamascelli, Dario},
TITLE = {Excitation Dynamics in Chain-Mapped Environments},
JOURNAL = {Entropy},
VOLUME = {22},
YEAR = {2020},
NUMBER = {11},
ARTICLE-NUMBER = {1320},
URL = {https://www.mdpi.com/1099-4300/22/11/1320},
PubMedID = {33287085},
ISSN = {1099-4300},
DOI = {10.3390/e22111320}
}

@article{deVega2015,
  title = {How to discretize a quantum bath for real-time evolution},
  author = {de Vega, In\'es and Schollw\"ock, Ulrich and Wolf, F. Alexander},
  journal = {Phys. Rev. B},
  volume = {92},
  issue = {15},
  pages = {155126},
  numpages = {14},
  year = {2015},
  month = {Oct},
  publisher = {American Physical Society},
  doi = {10.1103/PhysRevB.92.155126},
  url = {https://link.aps.org/doi/10.1103/PhysRevB.92.155126}
}

@article{Lambert2019,
  title = {Modelling the ultra-strongly coupled spin-boson model with unphysical modes},
  volume = {10},
  number = {1},
  journal = {Nature Communications},
  doi = {10.1038/s41467-019-11656-1},
  author = {Lambert, Neill and Ahmed, Shahnawaz and Cirio, Mauro and Nori, Franco},
  year = {2019},
  pages = {3721},
  eprint = {https://doi.org/10.1038/s41467-019-11656-1},
  
}

@ARTICLE{Hunter2024,
  title     = "Environmentally driven symmetry breaking quenches dual
               fluorescence in proflavine",
  author    = "Hunter, Kye E and Mao, Yuezhi and Chin, Alex W and Zuehlsdorff,
               Tim J",
  journal   = "J. Phys. Chem. Lett.",
  publisher = "American Chemical Society (ACS)",
  volume    =  15,
  number    =  17,
  pages     = "4623--4632",
  month     =  may,
  year      =  2024
}

@article{SongShi2017,
    author = {Song, Kai and Shi, Qiang},
    title = {Theoretical study of photoinduced proton coupled electron transfer reaction using the non-perturbative hierarchical equations of motion method},
    journal = {J. Chem. Phys.},
    volume = {146},
    number = {18},
    pages = {184108},
    year = {2017},
    month = {05},
    issn = {0021-9606},
    doi = {10.1063/1.4982928},
    url = {https://doi.org/10.1063/1.4982928},

}

@article{Ting2015,
  title = {Nonperturbative stochastic dynamics driven by strongly correlated colored noise},
  author = {Jing, Jun and Li, Rui and You, J. Q. and Yu, Ting},
  journal = {Phys. Rev. A},
  volume = {91},
  issue = {2},
  pages = {022109},
  numpages = {6},
  year = {2015},
  month = {Feb},
  publisher = {American Physical Society},
  doi = {10.1103/PhysRevA.91.022109},
  url = {https://link.aps.org/doi/10.1103/PhysRevA.91.022109}
}

@article{Lacroix2021,
  title = {Unveiling non-Markovian spacetime signaling in open quantum systems with long-range tensor network dynamics},
  author = {Lacroix, Thibaut and Dunnett, Angus and Gribben, Dominic and Lovett, Brendon W. and Chin, Alex},
  journal = {Phys. Rev. A},
  volume = {104},
  issue = {5},
  pages = {052204},
  numpages = {14},
  year = {2021},
  month = {Nov},
  publisher = {American Physical Society},
  doi = {10.1103/PhysRevA.104.052204},
  url = {https://link.aps.org/doi/10.1103/PhysRevA.104.052204}
}

@article{Burkhard2025,
  title = {Characterizing correlated noise with single-qubit operations},
  author = {Gul\'acsi, Bal\'azs and Kattem\"olle, Joris and Burkard, Guido},
  journal = {Phys. Rev. Res.},
  volume = {7},
  issue = {4},
  pages = {L042067},
  numpages = {6},
  year = {2025},
  month = {Dec},
  publisher = {American Physical Society},
  doi = {10.1103/k2lx-vfqp},
  url = {https://link.aps.org/doi/10.1103/k2lx-vfqp}
}

@article{Tanimura2024,
    author = {Koyanagi, Shoki and Tanimura, Yoshitaka},
    title = {Hierarchical equations of motion for multiple baths (HEOM-MB) and their application to {C}arnot cycle},
    journal = {J. Chem. Phys.},
    volume = {161},
    number = {16},
    pages = {162501},
    year = {2024},
    month = {10},
    issn = {0021-9606},
    doi = {10.1063/5.0232073},
    url = {https://doi.org/10.1063/5.0232073},

}

@article{Nalbach2010,
doi = {10.1088/1367-2630/12/6/065043},
url = {https://doi.org/10.1088/1367-2630/12/6/065043},
year = {2010},
month = {jun},
publisher = {},
volume = {12},
number = {6},
pages = {065043},
author = {Nalbach, P and Eckel, J and Thorwart, M},
title = {Quantum coherent biomolecular energy transfer with spatially correlated fluctuations},
journal = {New Journal of Physics}
}

@article{Harper2023,
  author = {Robin Harper and Steven T. Flammia},
  title = {Learning Correlated Noise in a 39-Qubit Quantum Processor},
  journal = {PRX Quantum},
  volume = {4},
  pages = {040311},
  year = {2023},
  doi = {10.1103/PRXQuantum.4.040311}
}

@article{Dash2024,
  author = {Nihar Ranjan Dash and Sanjoy Dutta and R. Srikanth and Subhashish Banerjee},
  title = {Concatenating quantum error-correcting codes with decoherence-free subspaces and vice versa},
  journal = {Physical Review A},
  volume = {109},
  pages = {062411},
  year = {2024},
  doi = {10.1103/PhysRevA.109.062411}
}

@article{Prior2010,
  title = {Efficient Simulation of Strong System-Environment Interactions},
  author = {Prior, Javier and Chin, Alex W. and Huelga, Susana F. and Plenio, Martin B.},
  journal = {Phys. Rev. Lett.},
  volume = {105},
  issue = {5},
  pages = {050404},
  numpages = {4},
  year = {2010},
  month = {Jul},
  publisher = {American Physical Society},
  doi = {10.1103/PhysRevLett.105.050404},
}

@article{Franco2025,
    author = {Chen, Xinxian and Franco, Ignacio},
    title = {Tree tensor network hierarchical equations of motion based on time-dependent variational principle for efficient open quantum dynamics in structured thermal environments},
    journal = {J. Chem. Phys.},
    volume = {163},
    number = {10},
    pages = {104109},
    year = {2025},
    month = {09},
    issn = {0021-9606},
    doi = {10.1063/5.0278591},
    url = {https://doi.org/10.1063/5.0278591},
}

@article{NakamuraAnkerhold2026,
  title = {Entanglement dynamics and performance of two-qubit gates for superconducting qubits under non-Markovian effects},
  author = {Nakamura, Kiyoto and Ankerhold, Joachim},
  journal = {Phys. Rev. Res.},
  volume = {8},
  issue = {1},
  pages = {013337},
  numpages = {23},
  year = {2026},
  month = {Mar},
  publisher = {American Physical Society},
  doi = {10.1103/b5jp-s6t2},
  url = {https://link.aps.org/doi/10.1103/b5jp-s6t2}
}

@article{Lidar1999,
  title = {Concatenating Decoherence-Free Subspaces with Quantum Error Correcting Codes},
  author = {Lidar, D. A. and Bacon, D. and Whaley, K. B.},
  journal = {Phys. Rev. Lett.},
  volume = {82},
  issue = {22},
  pages = {4556--4559},
  numpages = {0},
  year = {1999},
  month = {May},
  publisher = {American Physical Society},
  doi = {10.1103/PhysRevLett.82.4556},
  url = {https://link.aps.org/doi/10.1103/PhysRevLett.82.4556}
}

@article{Lidar2001,
  title = {Decoherence-free subspaces for multiple-qubit errors. I. Characterization},
  author = {Lidar, Daniel A. and Bacon, Dave and Kempe, Julia and Whaley, K. B.},
  journal = {Phys. Rev. A},
  volume = {63},
  issue = {2},
  pages = {022306},
  numpages = {13},
  year = {2001},
  month = {Jan},
  publisher = {American Physical Society},
  doi = {10.1103/PhysRevA.63.022306},
  url = {https://link.aps.org/doi/10.1103/PhysRevA.63.022306}
}

@article{Quiroz2024,
doi = {10.1088/1361-6633/ad6805},
url = {https://doi.org/10.1088/1361-6633/ad6805},
year = {2024},
month = {aug},
publisher = {IOP Publishing},
volume = {87},
number = {9},
pages = {097601},
author = {Quiroz, Gregory and Pokharel, Bibek and Boen, Joseph and Tewala, Lina and Tripathi, Vinay and Williams, Devon and Wu, Lian-Ao and Titum, Paraj and Schultz, Kevin and Lidar, Daniel},
title = {Dynamically generated decoherence-free subspaces and subsystems on superconducting qubits},
journal = {Reports on Progress in Physics}
}

@inbook{Lidar2014,
author = {Lidar, Daniel A.},
publisher = {John Wiley and Sons, Ltd},
isbn = {9781118742631},
title = {Review of Decoherence-Free Subspaces, Noiseless Subsystems, and Dynamical Decoupling},
booktitle = {Quantum Information and Computation for Chemistry},
chapter = {},
pages = {295-354},
doi = {https://doi.org/10.1002/9781118742631.ch11},
url = {https://onlinelibrary.wiley.com/doi/abs/10.1002/9781118742631.ch11},
year = {2014}
}

@article{Bredas2017,
	Author = {Br{\'e}das, Jean-Luc and Sargent, Edward H and Scholes, Gregory D},
	Journal = {Nat. materials},
	Number = {1},
	Pages = {35},
	Publisher = {Nature Publishing Group},
	Title = {Photovoltaic concepts inspired by coherence effects in photosynthetic systems},
	Volume = {16},
	Year = {2017}}

@article{Mancal2020,
title = {A decade with quantum coherence: How our past became classical and the future turned quantum},
journal = {Chem. Phys.},
volume = {532},
pages = {110663},
year = {2020},
issn = {0301-0104},
doi = {https://doi.org/10.1016/j.chemphys.2019.110663},
url = {https://www.sciencedirect.com/science/article/pii/S0301010419308067},
author = {Tomáš Mančal}
}

@article{ChinPRL2013,
  title={Efficient biologically inspired photocell enhanced by delocalized quantum states},
  author={Creatore, Celestino and Parker, M Andy and Emmott, Stephen and Chin, Alex W},
  journal={Phys. Rev. Lett.},
  volume={111},
  number={25},
  pages={253601},
  year={2013},
  publisher={APS}
}

@misc{Borrelli2026,
      title={Spectral Twisting in a Common Bosonic Reservoir: Fragility of Two-Qubit Dark-State Protection}, 
      author={Fabio Borrelli and Giovanni Miano and Carlo Forestiere},
      year={2026},
      eprint={2609.06802},
      archivePrefix={arXiv},
      primaryClass={quant-ph},
      url={https://arxiv.org/abs/2609.06802}, 
}

@article{Loss2024,
  title={Spatially correlated classical and quantum noise in driven qubits},
  author={Zou, Ji and Bosco, Stefano and Loss, Daniel },
  journal={npj Quantum Information},
  volume={10},
  number={1},
  pages={46},
  year={2024},
  doi={https://doi.org/10.1038/s41534-024-00842-9},
}

@misc{Chen2026,
      title={Correlated memory effect of environment in radical-pair magnetoreception}, 
      author={Shixuan Chen and Yao Wang and Rui-Xue Xu and YiJing Yan},
      year={2026},
      eprint={2610.02712},
      archivePrefix={arXiv},
      primaryClass={quant-ph},
      url={https://arxiv.org/abs/2610.02712}, 
}

@article{Viola2020,
  title = {Two-Qubit Spectroscopy of Spatiotemporally Correlated Quantum Noise in Superconducting Qubits},
  author = {von L{\"u}pke, Uwe and Beaudoin, F{\'e}lix and Norris, Leigh M. and Sung, Youngkyu and Winik, Roni and Qiu, Jack Y. and Kjaergaard, Morten and Kim, David and Yoder, Jonilyn and Gustavsson, Simon and Viola, Lorenza and Oliver, William D.},
  journal = {PRX Quantum},
  volume = {1},
  issue = {1},
  pages = {010305},
  numpages = {23},
  year = {2020},
  month = {Sep},
  publisher = {American Physical Society},
  doi = {10.1103/PRXQuantum.1.010305},
  url = {https://link.aps.org/doi/10.1103/PRXQuantum.1.010305}
}

@article{Yoneda2023,
  title = {Noise-correlation spectrum for a pair of spin qubits in silicon},
  author = {Yoneda, J. and Rojas-Arias, J. S. and  Stano, P. and Takeda, K. and Noiri, A. and Nakajima, T. and Loss, D. and Tarucha, S.},
  journal = {Nature Physics},
  volume = {19},
  issue = {12},
  pages = {1793},
  numpages = {5},
  year = {2023},
  doi = {10.1038/s41567-023-02238-6},
  url = { https://doi.org/10.1038/s41567-023-02238-6}
}

@article{Donnelly2025,
  title = {Noise correlations in an atom-based quantum dot array},
  author = {Donnelly, M.B. and Rowlands, J. and Kranz, L. and Hsueh, Y.L. and Chung, Y. and Timofeev, A.V. and Geng, H. and Singh-Gregory, P. and Gorman, S.K. and Keizer, J.G. and Rahman, R. and Simmons, M.Y.},
  journal = {Phys. Rev. Appl.},
  volume = {23},
  issue = {6},
  pages = {064058},
  numpages = {9},
  year = {2025},
  month = {Jun},
  publisher = {American Physical Society},
  doi = {10.1103/kr2l-c97c},
  url = {https://link.aps.org/doi/10.1103/kr2l-c97c}
}

@article{Bittner2024,
author = {Eric R. Bittner and Hao Li and S. A. Shah and Carlos Silva-Acuña and Andrei Piryatinski},
title = {Correlated noise enhancement of coherence and fidelity in coupled qubits},
journal = {Philosophical Magazine},
volume = {104},
number = {13-14},
pages = {630--646},
year = {2024},
publisher = {Taylor \& Francis},
doi = {10.1080/14786435.2024.2341011},
URL = { 
        https://doi.org/10.1080/14786435.2024.2341011
},
eprint = {    
        https://doi.org/10.1080/14786435.2024.2341011 
}

}

@misc{Amezcua2026,
      title={Assessing Spatiotemporally Correlated Noise in Superconducting Qubits via Pulse-Based Quantum Noise Spectroscopy}, 
      author={Mayra Amezcua and Leigh Norris and Tom Gilliss and Ryan Sitler and James Shackford and Gregory Quiroz and Kevin Schultz},
      year={2026},
      eprint={2603.19373},
      archivePrefix={arXiv},
      primaryClass={quant-ph},
      url={https://arxiv.org/abs/2603.19373}, 
}

@article{Iglesia2023,
author = {de la Iglesia, Manuel D. and Lardizabal, Carlos F. and Loebens, Newton },
title = {Quantum Markov chains on the line: matrix orthogonal polynomials, spectral measures and their statistics},
journal = {Quantum Information Processing},
volume = {22},
number = {1},
pages = {60},
year = {2023},
doi = {10.1007/s11128-022-03808-y},
URL = { 
        https://doi.org/10.1007/s11128-022-03808-y
}

}

@article{Zambrini2021,
author = {Cattaneo, Marco and Giorgi, Gian Luca and Maniscalco, Sabrina and Paraoanu, Gheorghe Sorin and Zambrini, Roberta},
title = {Bath-Induced Collective Phenomena on Superconducting Qubits: Synchronization, Subradiance, and Entanglement Generation},
journal = {Annalen der Physik},
volume = {533},
number = {5},
pages = {2100038},
doi = {https://doi.org/10.1002/andp.202100038},
url = {https://onlinelibrary.wiley.com/doi/abs/10.1002/andp.202100038},
eprint = {https://onlinelibrary.wiley.com/doi/pdf/10.1002/andp.202100038},
year = {2021}
}

\end{document}